\documentclass[sigconf]{acmart}
\AtBeginDocument{%
  }

\setcopyright{acmlicensed}
\copyrightyear{2026}
\acmYear{2026}
\acmDOI{XXXXXXX.XXXXXXX}
\acmConference[Conference acronym 'XX]{Make sure to enter the correct
  conference title from your rights confirmation email}{}{Woodstock, NY}

\usepackage{mathtools}
\usepackage{algorithm}
\usepackage[noEnd, indLines]{algpseudocodex}

\usepackage{float}
\usepackage{caption}
\usepackage{subcaption}
\usepackage{booktabs}
\usepackage{setspace}
\usepackage{enumitem}
\usepackage{makecell}
\usepackage{tikz}
\usepackage{bm}
\usepackage{colortbl}

\usepackage{flushend}
\usepackage{xspace,balance}

\usepackage{multirow}
\usepackage[capitalise]{cleveref}
\usepackage{pgfplots}
\pgfplotsset{compat=1.18}
\usetikzlibrary{patterns,calc,external}

\newtheorem{theorem}{Theorem}[section]
\newtheorem{definition}[theorem]{Definition}
\newtheorem{lemma}[theorem]{Lemma}

\DeclareMathOperator*{\argmax}{arg\,max}
\DeclareMathOperator*{\argmin}{arg\,min}
\let\bksls\backslash

\allowdisplaybreaks

\algrenewcommand\algorithmicrequire{\textbf{Input:}}
\algrenewcommand\algorithmicensure{\textbf{Output:}}

\newcommand{\rrsets}{\mathcal{R}}

\newcommand{\abs}[1]{\left| #1 \right|}

\newcommand{\OPT}{\textrm{OPT}}

\newcommand{\expect}[1]{\mathbb{E}\left[ #1 \right]}

\newcommand{\anglePair}[1]{\langle #1 \rangle}

\newcommand{\greedyFactor}{1-1/\mathrm{e}-\varepsilon}
\newcommand{\puv}{p_{u,v}}

\newcommand{\mc}{\textsf{MC}\xspace}

\newcommand{\subsim}{\textsf{SUBSIM}\xspace}

\definecolor{849B81}{RGB}{132, 155, 145}
\definecolor{E1CCB1}{RGB}{225, 204, 177}
\definecolor{D4BAAD}{RGB}{212, 186, 173}
\definecolor{C2CEDC}{RGB}{194, 206, 220}
\definecolor{PINK2}{HTML}{FEB3AE}
\definecolor{PINK3}{HTML}{F66F69}
\definecolor{BLUE1}{HTML}{1597A5}
\definecolor{DARKGREEN}{HTML}{0E606B}
\definecolor{GREEN}{HTML}{82B29A}
\definecolor{PURPLE}{HTML}{8983BF}
\definecolor{brown}{RGB}{165,42,42}
\definecolor{crimson2253137}{RGB}{225,31,37}
\definecolor{darkgray176}{RGB}{176,176,176}
\definecolor{darkolivegreen6910756}{RGB}{69,107,56}
\definecolor{orange}{RGB}{255,165,0}
\definecolor{purple}{RGB}{128,0,128}
\definecolor{steelblue76139192}{RGB}{76,139,192}
\definecolor{lightpurple}{RGB}{192,119,189}
\definecolor{lightgreen}{HTML}{77ac30}
\definecolor{my_green}{HTML}{008080}
\definecolor{new_blue}{HTML}{5175C6}
\definecolor{darkyellow}{HTML}{DBA800}

\def\addlegendimage{\csname pgfplots@addlegendimage\endcsname}

\makeatletter
\newcommand\footnoteref[1]{\protected@xdef\@thefnmark{\ref{#1}}\@footnotemark}
\makeatother

\newcommand{\spara}[1]{\vspace{1.5mm}\noindent\textbf{#1.}}

\newcommand{\ie}{{i.e.,}\xspace}
\newcommand{\eg}{{e.g.,}\xspace}
\newcommand{\e}{\ensuremath{\mathrm{e}}}

\newcommand{\ag}{\textsf{AG}\xspace}
\newcommand{\gr}{\textsf{GR}\xspace}
\newcommand{\cbfm}{\textsf{CBFM}\xspace}
\newcommand{\sandimin}{\textsf{SandIMIN}\xspace}
\newcommand{\ours}{\textsf{RF-S}\xspace}
\newcommand{\ourg}{\textsf{RF-G}\xspace}

\begin{document}

\title{Influence Minimization Made Simple}




\author{Xiaolong Chen}
\affiliation{%
  \institution{The University of Hong Kong}
  \city{Hong Kong SAR}
  \country{China}}
\email{xchen00@hku.hk}


\renewcommand{\shortauthors}{Xiaolong Chen}

\begin{abstract}
\textit{Influence minimization} (IMIN), an important algorithmic problem in social network analysis, aims to select $k$ nodes to block such that the influence spread of a given seed set $S$ is minimized. The problem is particularly challenging under the \textit{independent cascade} (IC) model due to its APX-hardness. Existing methods mainly follow two paradigms, greedy and sandwich. The state-of-the-art sandwich framework offers theoretical guarantees while achieving greater computational efficiency than greedy heuristics. However, despite these efficiency gains, existing sandwich-based methods still struggle to scale to billion-size graphs. Meanwhile, greedy-based methods can empirically achieve comparable or even better solution quality than sandwich-based approaches, but their high computational cost limits their applicability to large networks. In this paper, we propose more scalable algorithms for both frameworks. We begin with a new sampling structure termed the \textit{reverse flow sketch}, which enables unbiased estimation on IMIN's objective function as well as its bounding functions. Building upon these estimators, we develop a sandwich-based algorithm \textsf{RF-S} and a greedy-based one \textsf{RF-G}. We also identify an issue in the approximation guarantee established for existing sandwich-based methods and provide a revised analysis. Our methods are conceptually simple, requiring only minor modifications to the sampling scheme and no new concentration bounds beyond those established in the influence maximization literature. Experiments on $10$ datasets demonstrate their effectiveness and efficiency. Across all tested settings, \textsf{RF-S} consistently outperforms the state of the art, achieving speedups ranging from $1.19\times$ to $1076.31\times$ with comparable solution quality, and \textsf{RF-G} is orders of magnitude faster than previous greedy baselines. To our knowledge, this work is the first to demonstrate efficient IMIN solving on the billion-edge Twitter dataset.
\end{abstract}




\maketitle
\section{Introduction}
\label{sec:intro}

The proliferation of the Internet has given rise to a wide range of online social networks (OSNs), which have substantially expanded the capacity of individuals to disseminate their views and to obtain information. By exploiting the connections established among users, information and opinions propagate across OSNs through word-of-mouth effects \cite{domingos2001mining,bhattacharya2012sharing}. The same mechanisms, however, make OSNs equally effective at spreading misinformation, with consequences from economic damage to social instability \cite{allcott2017social,gisondi2022deadly}. As a result, limiting the diffusion of misinformation has attracted considerable research attention \cite{wang2013negative,xie2023minimizing,sandimin2024VLDB,wang2025time}. A widely studied strategy is to identify and remove a set of critical nodes (\ie blockers), so as to disrupt the propagation paths of misinformation. Wang et al.~\cite{wang2013negative} formalize this task as an
optimization problem termed \emph{influence minimization} (IMIN). Given a graph $G$, a seed set $S$ and a budget $k$, IMIN seeks a set of $k$ blockers whose removal minimizes the influence spread of $S$, i.e., the expected number of nodes activated by $S$ under a specified diffusion model.

The IMIN problem is notoriously challenging under the \textit{independent cascade} (IC) model \cite{kempe2003maximizing} due to its APX-hardness \cite{xie2023minimizing}, which means that it admits no polynomial-time approximation scheme unless P = NP. Existing methods generally fall into two paradigms, greedy and sandwich. Greedy heuristics optimize the objective directly without any approximation guarantee, and existing implementations~\cite{xie2023minimizing,wang2013negative} suffer from low efficiency due to re-sampling after each node selection. Sandwich-based methods instead seek data-dependent approximation guarantees by maximizing submodular bounds on the objective function. Recent methods \cite{wang2025time,sandimin2024VLDB} following this framework achieve greater computational efficiency than greedy-based approaches. However, despite these advances, the scalability of existing algorithms remains limited. Even the state-of-the-art method \cite{wang2025time} requires hours to process Orkut, a graph with over $100$ million edges, and, to our knowledge, no prior study has demonstrated scalability to billion-scale graphs. Moreover, empirical results show that sandwich-based methods do not consistently outperform greedy heuristics in solution quality~\cite{wang2025time,sandimin2024VLDB}. These observations motivate two research questions: (i) Can we further improve the efficiency of state-of-the-art methods? (ii) Can we design a greedy-based algorithm with computational efficiency comparable to that of sandwich-based ones?

We address both questions by introducing a new sampling structure, termed the \textit{reverse flow sketch}, which records the influence flow structure from $s$ to a root node. We show that random reverse flow sketches provide unbiased estimators for the original IMIN objective as well as its two submodular bounding functions. Building on the estimators, we develop \ourg and \ours (\underline{R}everse-\underline{F}low-sketch-based \underline{G}reedy / \underline{S}andwich). Our algorithms are conceptually simple, requiring minor modifications to the sampling scheme and no new concentration bound beyond existing \textit{influence maximization} (IMAX) studies \cite{tang2018online}. In addition, we identify a mismatch in prior approximation guarantees \cite{sandimin2024VLDB}, which are stated in terms of the \emph{decreased} spread but rely on \emph{residual} influence estimation in their analysis. To address this, we provide a revised guarantee in terms of residual influence that aligns with this evaluation practice. We conduct extensive experiments on $10$ real-world graphs. The sandwich-based \ours achieves speedups ranging from $1.29\times$ to $1076.31\times$ over the state-of-the-art method while maintaining comparable solution quality. The greedy-based \ourg also substantially outperforms existing greedy methods in efficiency, by up to several orders of magnitude. To our knowledge, our algorithms are the first IMIN methods demonstrated to handle a billion-scale graph.

\spara{Contributions} We summarize our main contributions as follows.
\begin{enumerate}[leftmargin=2em,topsep=2pt]
    \item We propose a new sampling structure, termed the reverse flow sketch, which can be used to unbiasedly estimate the IMIN objective and its bounding functions (\S \ref{sec:rf}).
    \item Using the proposed estimators, we develop two conceptually simple yet efficient algorithms under the greedy and sandwich frameworks. We also identify an issue in prior sandwich approximation analysis and provide a corrected guarantee (\S~\ref{sec:algs}).
    \item Extensive experiments are conducted to validate our methods' effectiveness and efficiency (\S \ref{sec:exp}). To date, this is the first work on IMIN to demonstrate scalability to a billion-scale graph.
\end{enumerate}

\noindent \textit{Missing proofs could be found in Appendix \ref{app:proof}.}

\begin{small}
\begin{table}[!t]
\centering
\caption{Frequently used notations}
\label{tab:freq}
\vspace{-3mm}
\begin{tabular}[t]{|l|l|}
\hline
Notation & Description \\
\hline
$G$\ \ & A social network\\
\hline
$V, E$\ \ & The set of nodes and edges, respectively\\
\hline
$n, m$\ \ & \makecell{The number of nodes and edges in $G$}\\
\hline
$k$\ \ & The number of blockers to be selected\\
\hline
$S, s$\ \ & The seed set, the unified seed node\\
\hline
$\sigma_G(S)$\ \ & \makecell{The influence spread of $S$ in the graph $G$}\\
\hline
$D_s(B)$\ \ & \makecell{The decreased spread of brought by $B$, \ie\\
$D_s(B) =\sigma_G(s) - \sigma_{G[V\setminus B]}(s) $}\\
\hline
$\overline{D_s}(\cdot), \underline{D_s}(\cdot)$\ \ & The upper and lower bound of $D_s(\cdot)$\\
\hline
$R,\rrsets$ \ \ & A random RF sketch, a collection of RF sketches\\
\hline
$\Lambda_\mathcal{X}(S)$ \ \ & \makecell{The number of sets in $\mathcal{X}$ that intersect with $S$}\\
\hline
\end{tabular}
\end{table}
\end{small}

\section{Preliminaries}\label{sec:prelim}
In this section, we review necessary preliminaries for the IMIN problem, and introduce the renowned \textit{reverse influence sampling} (RIS) technique \cite{borgs2014maximizing} that has been widely adopted to solve \textit{influence maximization} (IMAX) \cite{kempe2003maximizing} and its variants \cite{peng2021dynamic,ohsaka2016dynamic,rui2023scalable,huang2024matroid,feng2024efficient}. Frequently used notations are summarized in \Cref{tab:freq}, most of which are consistent with those used in previous studies \cite{wang2025time,sandimin2024VLDB}.

\subsection{Problem Definition}
\textbf{Graph terminology.} Consider a graph $G=(V,E)$ with a node set $V$ and a directed edge set $E$, where $\abs{V}=n$ and $\abs{E}=m$. Every edge $\anglePair{u,v} \in E$ is attached with a propagation probability $\puv \in [0,1]$, indicating the probability that $u$ can activate $v$. We use $N_{\rm in}(v)$ (resp. $N_{\rm out}(v)$) to denote the in-neighbors (resp. out-neighbors) of $v$ in $G$.

\spara{Influence propagation} This paper focuses on the \textit{independent cascade} (IC) model, which is widely adopted to characterize information propagation in the literature \cite{kempe2003maximizing,tang2014influence,tang2015influence,tang2018online,xie2023minimizing,sandimin2024VLDB}. With a given seed set $S \subseteq V$, the influence propagation under the IC model is detailed below. Initially, at timestamp $0$, the seed nodes are activated, while others are inactive. When a node first becomes activated at timestamp $i$, it has one single chance to activate each of its inactive neighbors with the corresponding edge probability at timestamp $i+1$, and this node will remain active until the end of the propagation process. The process terminates when no further nodes can be activated.

The information propagation process could also be described by the \textit{live-edge} representation \cite{kempe2003maximizing}. For the IC model, after we independently remove each edge $\anglePair{u,v} \in E$ with probability $1-\puv$, the remaining graph is referred to as a \textit{realization} of $G$, which is denoted by $\phi$. That is, for a particular $\phi \sim G$, $\Pr[\phi] = \prod_{e \in E_\phi} p_e \prod_{e \in E \bksls E_\phi} (1-p_e)$, where $E_\phi$ is the edge set in $\phi$. Let $I_\phi(S)$ be the number of nodes reachable from $S$ in $\phi$. The influence spread of a seed set $S$ in $G$ is defined as $\sigma_G(S)=\sum_{\phi\sim G}\Pr[\phi]I_{\phi}(S)$. For a blocker set $B\subseteq V\setminus S$, the decreased spread achieved by blocking $B$ is defined as
\vspace{-1mm}
\begin{equation*}
D_S(B) \coloneqq \sigma_G(S)-\sigma_{G[V\setminus B]}(S),
\end{equation*}
where $G[V\setminus B]$ denotes the resulting graph obtained by removing the nodes in $B$ and their incident edges. For simplicity, we write $\sigma_G(\cdot)$ as $\sigma(\cdot)$ when referring to the original graph.

\spara{Problem statement} Given a directed social network $G=(V,E)$, a seed set $S$ to initiate propagation and a budget $k$, \textit{influence minimization} (IMIN) aims to identify a blocker set $B^\ast$ with at most $k$ nodes such that the decreased spread is maximized. That is,
\begin{equation}
    B^\ast = \argmax_{B\subseteq (V\setminus S), \abs{B}\leq k} D_S(B).
\end{equation}
This problem has been proved to be NP-hard and APX-hard unless P=NP \cite{xie2023minimizing}. Moreover, the objective function $D_S(\cdot)$ is monotone but not submodular, making it hard to obtain any non-trivial constant-factor approximation guarantee via a basic greedy algorithm.

When dealing with IMIN, a standard technique is to contract all seed nodes into one unified seed node $s$. Specifically, for each node $v$ in the out-neighbors of all seed nodes, we remove the edges pointing from the seeds to $v$ and add an edge from node $s$ to node $v$ with the probability $(1 - \prod_{u\in N_{\rm in}(v) \cap S} (1-p_{u,v}))$. Then the objective function $D_S(\cdot)$ is replaced by $D_s(\cdot)$. Let $V_s$ denote the set of nodes reachable from $s$ in $G$, and let $E_s=\{\langle u,v \rangle \in E:u,v\in V_s\}$ denote the edge set of the induced subgraph $G[V_s]$. We write $n_s=|V_s|$ and $m_s=|E_s|$ for their respective sizes. We will use the unified seed $s$ in the remainder of this paper. The preprocessing time is linear to the graph size and will be omitted in our analysis.

\subsection{Reverse Influence Sampling}\label{subset:RIS}
For the IMAX problem, a widely-used technique is called \textit{reverse influence sampling} (RIS) \cite{borgs2014maximizing}. It uses sketch samples called random \textit{reverse reachable} (RR) sets to estimate the expected spread of a seed set. A random RR set can be constructed in two steps: (i) select a node $v$ from $V$ uniformly at random, and (ii) collect a sample set $R$ of the nodes in $V$, such that for any $u\in V$, the probability that it appears in $R$ equals the probability that $u$ can activate $v$ in an influence propagation process. 

A key observation is established as follows.
\begin{lemma}[\cite{borgs2014maximizing}]
\label{lem:est_spread}
\vspace{-1mm}
For any seed set $S\subseteq V$ and a random RR set $R$,
\vspace{-1mm}
\begin{equation*}
    \sigma(S) = n\cdot \Pr[S\cap R \neq \emptyset].
\end{equation*}
\end{lemma}
According to Lemma~\ref{lem:est_spread}, the expected spread of any seed set $S$ can be estimated by random RR sets. Specifically, given a set $\rrsets$ of random RR sets, we say that an RR set $R\in \rrsets$ is \textit{covered} by a node set $S$ if $R\cap S \neq \emptyset$. Denote by $\Lambda_{\rrsets}(S)$ the number of RR sets that are covered by $S$, referred to as the coverage of $S$ in $\rrsets$. Then, $\frac{n}{\abs{\rrsets}} \Lambda_{\rrsets}(S)$ is an unbiased estimate of $\sigma(S)$. With RIS, \citet{borgs2014maximizing} propose a general framework for IMAX consisting of two steps. That is, we first (i) generate a set $\rrsets$ of random RR sets, and then (ii) greedily select a seed set $S^\ast$ to maximize their coverage on $\rrsets$. Subsequent IMAX algorithms \cite{tang2015influence,huang2017revisiting,tang2018online,guo2022influence,nguyen2016stop} further reduce costs through improving sampling efficiency. Prior work claims that RIS cannot be directly applied to IMIN \cite{xie2023minimizing,sandimin2024VLDB}.

\begin{algorithm}[!tbp]
\caption{Greedy Framework}\label{alg:greedy}
\begin{small}
    \begin{algorithmic}[1]
\Require The graph $G$, the unified seed node $s$, the blocker budget $k$, the estimate function $\widehat{D_s}(\cdot)$;
\Ensure An size-$k$ edge set $B$; 
\State $B \gets \emptyset$;
\For{$i\gets1$ to $k$}
    \State $v^\ast \gets \argmax_{v\in V \setminus (B \cup S)} \widehat{D_s}(v \vert B)$;\label{algline:greedyselection}
    \State $B \gets B \cup \{v^\ast\}$;
\EndFor
\State \Return $B$;
\end{algorithmic}
\end{small}
\end{algorithm}

\section{Existing Solutions Revisited}\label{sec:existing}
\subsection{Greedy Framework}
Despite lacking approximation guarantees, the greedy algorithm has been proven to be an effective strategy for IMIN. Let $D_s(u \vert B)$ be $D_s(B \cup \{u\}) - D_s(B)$ for convenience. The greedy framework (Algorithm \ref{alg:greedy}) starts with an empty blocker set $B=\emptyset$ and iteratively adds the node with the maximum marginal decreased spread (\ie $u^\ast=\argmax_{u\in (V \setminus B)} D_s(u \vert B)$) into $B$. However, the exact computation of $D_s(\cdot)$ is \#P-hard and thus, an unbiased estimator is essential to instantiate the greedy framework.

\spara{\mc} Initial studies \cite{wang2013negative,budak2011limiting} use Monte-Carlo simulation to estimate the decreased spread by $\widehat{D_s}(B) = \widehat{\sigma}_G(s) - \widehat{\sigma}_{G[V\setminus B]}(s)$, where $\widehat{\sigma}_G(s)$ denotes the estimated influence spread of $s$ in the graph $G$. However, evaluating each node through simulations at every greedy iteration incurs substantial computational overhead.

\spara{\ag and \gr} To improve the efficiency of the greedy framework, \citet{xie2023minimizing} proposed AdvancedGreedy (\ag) and GreedyReplace (\gr), with an estimator based on dominator trees. To explain the details, we introduce the following three concepts.

\begin{definition}[Dominator]
\vspace{-1mm}
    Given a realization $\phi$ and a source $s$, a node $u$ is called a \textit{dominator} of another node $v$ if and only if all paths from $s$ to $v$ in $\phi$ pass through $u$.
\end{definition}
\begin{definition}[Immediate Dominator]
\vspace{-1mm}
    Given a realization $\phi$ and a source $s$, a node $u$ is called an immediate dominator of $v$ if and only if $u$ dominates $v$ and every other dominator of $v$ dominates $u$, denoted by ${\rm idom}(v) = u$.
\end{definition}
\begin{definition}[Dominator Tree]
\vspace{-1mm}
    Given a realization $\phi$ and a unified seed $s$, the dominator tree of $\phi$ is induced by the edge set $\{\anglePair{{\rm idom}(u), u}: u \in V \setminus \{s\}\}$ with root $s$.
\end{definition}
\noindent They prove that, for each node $u \in V \setminus S$, the expected number of nodes protected by blocking $u$ (\ie $D_s(u)$) equals the expected size of the subtree rooted at $u$ in the DT. Based on this estimator, they develop \ag, which repeats the following procedure for $k$ iterations.
\begin{itemize}[leftmargin=1em]
    \item Sample a fresh collection $\Phi$ of random realizations from $G[V\setminus B]$.
    \item For each realization $\phi\in \Phi$, construct a dominator tree rooted at $s$ using the Lengauer--Tarjan algorithm. For each $v \in V \setminus S$, compute the size of the subtree rooted at $v$, denoted by $c_{\phi}(v)$.
    \item For each candidate $v\in V\setminus(S\cup B)$, estimate the marginal decrease in spread as $\widehat{D_s}(v \vert B)=\frac{1}{|\Phi|}\sum_{\phi\in \Phi}c_{\phi}(v)$. Select the node $v^\ast$ with the largest $\widehat{D_s}(v \vert B)$ and update $B \gets B \cup \{v^\ast\}$.
\end{itemize}

To prioritize out-neighbors, they further develop a two-stage algorithm \gr. First, it greedily selects nodes from $N_{\rm out}(s)$ by the estimated marginal gain until $\abs{B}=\min\{\abs{N_{\rm out}(s)},k\}$. In the second stage, it traverses $B$ reversely to the insertion order and greedily replaces the traversed node with the node with maximum $\widehat{D_s}(v|B)$. The algorithm terminates when no node is replaced.

\spara{Limitation} Despite their advantage over the \mc, \ag and \gr remain computationally expensive, as they have to re-sample a large number of realizations at each iteration.

\begin{algorithm}[t]
\caption{Sandwich Framework}
\label{alg:sandimin}
\algrenewcommand{\algorithmicrequire}{\textbf{Input:}}
\algrenewcommand{\algorithmicensure}{\textbf{Output:}}
\begin{small}
    \begin{algorithmic}[1]
    \Require The graph $G$, the unified seed node $s$, the budget $k$, and the error parameters $\alpha_L,\alpha_U,\delta,\gamma$, upper bound $\overline{D_s}(\cdot)$, lower bound $\underline{D_s}(\cdot)$
    \Ensure The blocker set $B$.

    
    \State $B_U \gets$ an $\alpha_U$-approximate solution for maximizing $\overline{D_s}(\cdot)$;
    \State $B_L \gets$ an $\alpha_L$-approximate solution for maximizing $\underline{D_s}(\cdot)$;

    \State $B_H \gets$ a heuristic solution for the original problem;

    \State $\widehat{\sigma}_{G[V\setminus\cdot]}(s) \gets$ the $(\gamma,\delta)$-estimate of $\sigma_{G[V\setminus\cdot]}(s)$;
    \State $B \gets \arg\min_{B^\ast\in\{B_L,B_U,B_H\}}
        \widehat{\sigma}_{G[V\setminus B^\ast]}(s)$;
    \State \Return $B$;
\end{algorithmic}
\end{small}
\end{algorithm}

\subsection{Sandwich Framework}
\textbf{\sandimin.} \citet{sandimin2024VLDB} propose a sandwich approximation strategy for IMIN, \ie \sandimin. The pseudocode is given by \Cref{alg:sandimin}. Rather than directly maximizing $D_s(\cdot)$, it maximizes a submodular upper bound $\overline{D_s}(\cdot)$ and a submodular lower bound $\underline{D_s}(\cdot)$, obtaining $(1-1/\e-\varepsilon)$-approximate solutions $B_U$ and $B_L$ (\ie $\alpha_L=\alpha_U=1-1/\e-\varepsilon$), respectively. It also generates a heuristic solution $B_H$. Finally, it obtains $(\gamma,\delta)$-estimates\footnote{$\hat{X}$ is a $(\gamma,\delta)$-estimate of $X>0$ if $\Pr[\abs{\hat{X}-X}>\gamma X]\le\delta$.} of the residual influence for all three candidates~\cite{zhu20212} and returns the best one. We detail the bounds below.

\emph{\underline{Lower bound}.} The lower bounding function counts nodes protected by at least one blocker acting alone, ignoring protection that requires multiple blockers. Formally, it is defined by 
\vspace{-1mm}
\begin{small}
    \begin{equation}
    \vspace{-1mm}
    \underline{D_s}(B) \coloneqq \sum\nolimits_{\phi \sim G} \Pr[\phi] \cdot \abs{\bigcup\nolimits_{v \in B} N_{\phi}(v)},
\end{equation}
\end{small}

\noindent where $N_{\phi} (v)$ denotes the set of nodes whose activation is prevented by blocking $v$ alone in $\phi$.

The estimation of $\underline{D_s}(B)$ runs as follows. We first sample a realization $\phi$ and run the Lengauer--Tarjan algorithm~\cite{lengauerTarjan} to build a dominator tree with respect to the unified seed~$s$ on the forward live graph induced by~$\phi$. For each node $u$ reachable from $s$, its common path (CP) set $C_\phi(s,u)$ is the set of nodes on the dominator-tree path from $s$ to $u$, excluding $s$ and $S$. Repeating this over $\theta$ independent realizations, we estimate $\underline{D_s}(B)$ by the average number of reachable non-seed nodes whose CP set intersects $B$:
\begin{small}
    \begin{equation*}
        \widehat{\underline{D_s}}(B)
    =
    \frac{1}{\theta}
    \sum_{i=1}^{\theta}
    \sum_{u\in R_{\phi_i}(s)\setminus S}
    \mathbb{I}\bigl[B\cap C_{\phi_i}(s,u)\neq\emptyset\bigr].
    \end{equation*}
    \vspace{-2mm}
\end{small}

\emph{\underline{Upper bound}.} The upper bound assumes that each blocker protects all non-seed nodes reachable from both the blocker and $s$. Formally, let $\phi_s$ be the subgraph of $\phi$ induced by $\Gamma_\phi(s)\setminus S$, where $\Gamma_\phi(s)$ denotes the nodes reachable from $s$ in $\phi$. The upper bounding function is defined as
\begin{small}
\vspace{-1mm}
    \begin{equation}
    \overline{D_s}(B) \coloneqq \sum\nolimits_{\phi \sim G} \Pr[\phi] \, I_{\phi_s}(B),
\end{equation}
\end{small}

\noindent where $I_{\phi_s}(B)$ denotes the number of nodes reachable from $B$
in $\phi_s$. 

To estimate the upper bound, \citet{sandimin2024VLDB} sample a realization $\phi$ and independently select a node $v$ uniformly from $V_s$. Unlike conventional RR sets, the local reverse reachable (LRR) set $L_\phi(v)$ is constructed within $\phi_s$ and contains all non-seed nodes reachable from $s$ and can reach $v$ in the same realization. If $v$ is unreachable from $s$, the sample is empty. Given a collection \(\mathcal{L}\) of such LRR sets, \(\overline{D_s}(B)\) can be unbiasedly estimated by
$
    \Lambda_{\mathcal{L}}(B)\cdot n_s/|\mathcal{L}|.
$

\spara{\cbfm} More recently, \citet{wang2025time} study a time-aware extension of IMIN and propose \cbfm, which also improves upon \sandimin for standard IMIN through two modifications.

\emph{\underline{Improved upper bound}.} For each non-seed node $v$ reachable from $s$ in a sampled realization, \cbfm retains one shortest path from $s$ to $v$ in a tree structure. Its upper bound counts $v$ only if $B$ intersects this path, rather than any path from $s$ to $v$. Since protecting $v$ requires blocking this path, the restriction preserves the upper-bound property while reducing overestimation.

\emph{\underline{Weighted sampling}.} To avoid empty samples, \cbfm simulates forward propagation from $s$, selects a reached non-seed node, and constructs lower- and upper-bound samples within this realization.

\spara{Limitation} Existing sampling methods typically simulate forward propagation from the seeds and construct sample sets from the resulting realization. Such an approach is time-consuming, especially when the seeds are influential, since the resulting subgraph initiated by the seeds would be large and the cost of generating sufficient samples is prohibitive. In addition, the derived approximation ratio is problematic since the final estimation is conducted on the influence spread instead of decreased spread.
\section{Efficient Estimation via RF Sketches}\label{sec:rf}
\subsection{Reverse Flow Sketch}
A major computational bottleneck in existing algorithms is estimating $D(\cdot)$, $\underline{D_s}(\cdot)$, and $\overline{D_s}(\cdot)$. Although RIS efficiently estimates the influence spread for IMAX, prior work~\cite{sandimin2024VLDB,xie2023minimizing} argues that it cannot directly estimate decreased spread. We address this limitation by extending RR sets to \textit{\underline{r}everse \underline{f}low (RF) sketches}, which preserve live-edge connectivity rather than only node membership during reverse traversal. We first define RF sketches and then show how to use them to estimate the objective and its bounding functions.
\begin{definition}[Reverse Flow Sketch]
\vspace{-1mm}
Given a target node $u$, a live-edge realization $\phi$, and a unified seed $s$, the \emph{reverse flow sketch} rooted at $u$ under $\phi$ is the subgraph $R=(V_R,E_R)$ induced by all nodes lying on at least one directed path from $s$ to $u$ in $\phi$. Thus, $E_R$ contains every live edge in $\phi$ with both endpoints in $V_R$. If $u$ is unreachable from $s$ in $\phi$, then $V_R=E_R=\emptyset$.
\end{definition}

\Cref{alg:rf_sample} presents the pseudocode for generating a random RF sketch, which proceeds in three steps.

\begin{itemize}[leftmargin=1em]
    \item Select a node $v$ from $V_s$ uniformly at random (line \ref{algl:root}).
    \item Conduct a stochastic reverse BFS from node $v$ (lines \ref{algl:bfs_st} -- \ref{algl:bfs_end}), recording all visited nodes and sampled live edges. If $s$ is reached, proceed to the next step. Otherwise, it returns an empty graph.
    \item Run a forward BFS from $s$ on the recorded subgraph and return the subgraph induced by the reached nodes (lines \ref{algl:fbfs_st} -- \ref{algl:end}).
\end{itemize}

The generation of RF sketches does not bring much overhead beyond the conventional RR set sampling procedure, with time complexity characterized by the following lemma.
\begin{lemma}\label{lem:samp_time}
\vspace{-1mm}
    Alg.~\ref{alg:rf_sample} runs in $O(\frac{m_s}{n_s}\expect{\sigma(v^\ast)})$ expected time, where $v^\ast$ is a random node drawn from $V_s$ with $\Pr [v^\ast = v] = \abs{N_{\rm in}(v)} / m_s$.
\end{lemma}

\begin{algorithm}[!tbp]
\caption{Random Reverse Flow Sketch Sampling}\label{alg:rf_sample}
\begin{small}
    \begin{algorithmic}[1]
\Require $G=(V,E)$, the unified seed $s$, probabilities $\{p_{w,u}\}$
\Ensure A random RF sketch $R$
\State Sample $v$ uniformly from nodes forward reachable from $s$;\label{algl:root}
\State Initialize $\mathrm{Adj} \gets \emptyset$; $Q \gets$ an empty queue; $Q.\mathrm{push}(v)$;\label{algl:bfs_st}
\While{$Q$ is not empty}
    \State $u \gets Q.\mathrm{pop}()$;
    \For{each in-neighbor $w$ of $u$}
        \If{$(w,u)$ is live with probability $p_{w,u}$}
            \State append $u$ to $\mathrm{Adj}(w)$;
            \If{$w$ has not been visited}
                \State $Q.\mathrm{push}(w)$; \label{algl:bfs_end}
            \EndIf
        \EndIf
    \EndFor
\EndWhile 
\If{$s$ is not met}
    \State \Return $\emptyset$;
\EndIf
\State $V_R \gets \emptyset$; $E_R \gets \emptyset$; $Q \gets$ an empty queue;
\State $Q.\mathrm{push}(s)$; $V_R \gets V_R \cup \{s\}$;\label{algl:fbfs_st}
\While{$Q$ is not empty}
    \State $u \gets Q.\mathrm{pop}()$;
    \For{each $v \in \mathrm{Adj}(u)$}
        \State $E_R \gets E_R \cup \{\langle u,v \rangle \}$;
        \If{$v \notin V_R$}
            \State $V_R \gets V_R \cup \{v\}$; $Q.\mathrm{push}(v)$; 
        \EndIf
    \EndFor
\EndWhile
\State \Return $R=(V_R,E_R)$;\label{algl:end}
\end{algorithmic}
\end{small}
\end{algorithm}

\subsection{Functions Estimation}
\textbf{Estimation of $D_s(\cdot)$.} According to the rationale of RIS, with a sufficient number of samples, the number of non-empty RF sketches estimates the influence of $s$. Then intuitively, given a blocker set $B$, the decreased spread could be estimated by the number of RF sketches whose influence flow from $s$ to the root will be blocked due to the removal of $B$. Motivated by this idea, Lemma~\ref{lem:est_ori} formalizes the RF-sketch-based estimator.

\begin{lemma}\label{lem:est_ori}
Let $R$ be a random RF sketch and let $B\oslash R$ denote the event that removing $B$ blocks all paths from $s$ to the root of $R$. For a unified seed $s$ and a blocker set $B$,
\begin{equation}
D_s(B)=n_s\cdot \Pr[(s\in V_R)\wedge (B\oslash R)].
\end{equation}
\end{lemma}
\vspace{-1mm}
\spara{Lower bound estimation} 
Recall that the lower bound only considers nodes that can be blocked by a single blocker in $B$, thereby ignoring the cases where multiple blockers must act jointly. In an RF sketch rooted at $v$, a single blocker has this effect exactly when it dominates $v$. This motivates the following definition.
\begin{definition}[Reverse Dominator Set]
\label{def:rd-set}
\vspace{-1mm}
Let $R$ be an RF sketch with unified seed $s$ and root $v$. If $R$ is not empty, the reverse dominator (RD) set $\mathtt{RD}(R)$ consists of $v$ together with every node in $V_R$ that dominates $v$ w.r.t. $s$ in $R$ (excluding $s$). Otherwise, $\mathtt{RD}(R) = \emptyset$.
\end{definition}

The following lemma gives the resulting unbiased estimator of the lower bounding function.
\begin{lemma}\label{lem:estlb}
    Let $R$ be a random RF sketch and $\mathtt{RD}(R)$ be the RD set constructed on $R$. We have
    \begin{equation}
        \underline{D_s}(B) = n_s \cdot \Pr[B\cap \mathtt{RD}(R) \neq \emptyset].
    \end{equation}
\end{lemma}
\vspace{-2mm}

\spara{Upper Bound Estimation} Intuitively, $\overline{D_s}(B)$ counts the nodes activated by $s$ through at least one path passing through $B$.  To ensure that blockers are reachable from $s$, \citet{sandimin2024VLDB} first sample a realization $\phi$ via forward propagation from $s$ and then restrict the RR set to $\phi_s$. RF sketches avoid this forward propagation step since their construction naturally retains only nodes lying on paths from $s$ to the root. Formally, we define the concept of \textit{reverse intermediary set} (RI set) as follows.

\begin{definition}[Reverse Intermediary Set]
\label{def:ri-set}
\vspace{-1mm}
Let $R$ be a reverse flow sketch with unified seed~$s$. If $R$ is not empty, the reverse intermediary (RI) set of~$R$, denoted by $\mathtt{RI}(R)$, is the set of vertices of~$R$ other than~$s$, i.e., $\mathtt{RI}(R)=V_R\setminus\{s\}$. Otherwise, $\mathtt{RI}(R) = \emptyset$.
\end{definition}
Similar to RIS \cite{borgs2014maximizing}, we can use random RI sets to estimate $\overline{D_s}(\cdot)$, which is theoretically supported by Lemma \ref{lem:RI_est}.

\begin{lemma}\label{lem:RI_est}
    Let $R$ be a random RF sketch and $\mathtt{RI}(R)$ be the RI set constructed on $R$. We have
    \begin{equation}
        \overline{D_s}(B) = n_s \cdot \Pr[B\cap \mathtt{RI}(R) \neq \emptyset].
    \end{equation}
\end{lemma}

For the improved upper bound of \cbfm~\cite{wang2025time}, we construct the RI set by keeping only the nodes on one shortest path from $s$ to the root of $R$, which can be handled by a standard BFS.

\section{RF-Based IMIN Algorithms}\label{sec:algs}
We next present our IMIN algorithms. Implementation details and pseudocode are deferred to Appendix~\ref{app:algs} due to limited space.
\subsection{RF-based Greedy}
We propose \ourg (\underline{R}everse-\underline{F}low-sketch-based \underline{G}reedy) by instantiating the \gr framework with the proposed RF sketch-based estimator. Instead of re-sampling after each selection, we incrementally update the RF sketches. Another issue is that we cannot fix a sampling budget beforehand like existing methods, because we inevitably encounter invalid samples. If we fix the number of samples for different datasets, we may run into circumstances where all RF sketches are empty and the algorithm will fail to return valid solutions. To tackle this, we propose to use another parameter $H$ to control the number of valid samples.

Details are given as follows. We first keep generating samples until the number of valid RF sketches reaches ~$H$. For each valid $R$, we initialize its RD set by running the Lengauer--Tarjan algorithm on $R$. Use $\mathcal{D}$ to denote the collection of RD sets over all random RF sketches, \ie $\mathcal{D} \coloneqq \{\mathtt{RD}(R): R \in \rrsets\}$. For blocker selection, \ourg follows the same two-stage scheme as \gr, but replaces the marginal gain $\widehat{D_s}(v|B)$ with $\Lambda_{\mathcal{D}}(v)$, drawing candidates from the out-neighbors of the seeds. Whenever a node is selected, we delete it from every sketch containing it, recompute the affected RD sets with the Lengauer--Tarjan algorithm, and update all coverage counts. In the replacement stage, we restore the sketches and re-apply the blocking operations of the remaining nodes, so that the coverage reflects the marginal contribution of each candidate.

The time complexity of \ourg is given by \Cref{thm:time_ourg}.
\begin{theorem}\label{thm:time_ourg}
    {\rm \ourg} runs in expected time
\begin{small}
        $$
        O\left(kH \tau \alpha (n_s) 
         + Hm_s\frac{\expect{\sigma(v^\ast)}}{\sigma(s)}
    \right),
        $$
    \end{small}
    \noindent where $v^\ast$ is a random node drawn from $V_s$ with probability proportional to its in-degree, $\tau \leq \min \left\{ m_s, \frac{\expect{\sigma(v^\ast)}}{\sigma(s)} m_s \right\}$ is the expected size of a valid RF sketch and $\alpha(\cdot)$ is the inverse Ackermann function.
\end{theorem}
Compared with \ag and \gr with runtime $O(k\theta m_s\alpha(m_s,n_s))$, the key difference is that \ourg draws each sample without simulating the propagation from $s$, so the per-sample cost scales with the valid RF sketch size $\tau$ rather than with $m_s$ when $\sigma(s) > \expect{\sigma(v^\ast)}$ (with both $\alpha(n_s)$ and $\alpha(m_s, n_s)$ being small constants in practice).

\subsection{RF-based Sandwich}
\textbf{Bounding functions maximization.} With the established estimators based on RD sets and RI sets, now we are ready to integrate them into the sandwich framework and maximize both bounding functions from a single collection of RF sketches. Define the collection of RI sets and RD sets as $\mathcal{I} \coloneqq \{\mathtt{RI}(R): R \in \rrsets\}$ and $\mathcal{D} \coloneqq  \{\mathtt{RD}(R): R \in \rrsets\}$, respectively. Both $\Lambda_{\mathcal{D}}(\cdot)$ and $\Lambda_{\mathcal{I}}(\cdot)$ take the same coverage form as the estimators used in RIS, and maximizing $\underline{D_s}(\cdot)$ and $\overline{D_s}(\cdot)$ reduces to maximum coverage over $\mathcal{D}$ and $\mathcal{I}$. Given sufficient samples, a greedy algorithm returns a $(1-1/\e-\varepsilon)$-approximate solution for each bounding function. This structural similarity lets us adopt the sampling framework of OPIM-C~\cite{tang2018online} directly, without deriving new concentration bounds. Incorporating this optimization scheme into the sandwich framework yields \ours (\underline{R}everse-\underline{F}low-sketch-based \underline{S}andwich). \Cref{thm:time_bm} characterizes the time complexity of the maximization procedure.

\begin{theorem}\label{thm:time_bm}
    When $\delta \leq 1/2$, the bounding functions maximization runs in expected time of
    \begin{small}
        $$
    O\left(\frac{(k\ln n_s + \ln(1/\delta)) (n_s + m_s) \expect{\sigma(v^\ast)}}{\varepsilon^2 \underline{D_s}(B_L^\circ)} \cdot \alpha \left(n_s \right) \right),
    $$
    \end{small}
    
    \noindent where $B_L^\circ$ is the optimal solution for maximizing $\underline{D_s}(\cdot)$, $v^\ast$ is a random node drawn from $V_s$ with probability proportional to its in-degree and $\alpha(\cdot)$ is the inverse Ackermann function.
\end{theorem}
Compared with \cbfm~\cite{wang2025time}, \Cref{thm:time_bm} improves the time complexity mainly through reducing the per-sample cost. Generating a random RD set takes $O\!\left(\frac{m_s}{n_s}\expect{\sigma(v^\ast)} \alpha(n_s)\right)$ expected time, whereas each sample in \cbfm takes $O(m_s\,\alpha(m_s,n_s))$ time.

\begin{table}[!tbp]
    \centering
    \caption{Datasets ($K=10^3$, $M=10^6$, $B=10^9$)}
    \label{table:datasets}
    \vspace{-3mm}
    \resizebox{\columnwidth}{!}{
    \begin{small}
        \begin{tabular}{|c|c|c|c|c|}
    \hline
    Name & $n$ & $m$ & Type & Avg. Degree \\
    \hline
    Email-core (EC)\ \ & 1.0K & 25.6K & Directed & 50.9\\
    \hline
    Facebook (FB)\ \ & 4.0K & 88.2K & Undirected & 43.7\\
    \hline
    Wiki-Vote (WV)\ \ & 7.1K & 103.7K & Directed & 29.2 \\
    \hline
    Flixster (FS)\ \ & 28.8K & 119.0K & Directed & 8.3\\
    \hline
    DBLP (DB)\ \ & 317.1K & 1.0M & Undirected & 6.6\\
    \hline
    Stanford (SF)\ \ & 281.9K & 2.3M & Directed & 16.4\\
    \hline
    YouTube (YT)\ \ & 1.1M & 3.0M & Undirected & 5.3\\
    \hline
    Pokec (PK)\ \ & 1.6M & 30.6M & Directed & 37.5\\
    \hline
    Orkut (OK)\ \ & 3.1M & 117.2M & Undirected & 76.3\\
    \hline
    Twitter (TT)\ \ & 41.7M & 1.5B & Directed & 70.5\\
    \hline
    \end{tabular}
    \end{small}
    }
    \end{table}

\spara{Revised approximation guarantee} The approximation analysis in prior work \cite{sandimin2024VLDB,wang2025time} contains a subtle mismatch between the optimized objective and the quantity used for final candidate selection. Specifically, the algorithm selects the candidate with the smallest estimated residual influence $\sigma_{G[V\setminus B]}(s)$, whereas the claimed guarantee is stated in terms of the decreased spread
$D_s(B)$ (\ie $D_s(B) \geq \eta D_s(B^\circ)$, where $B^\circ$ is the optimal solution and $\eta$ is the data-dependent ratio). For notational brevity, write $\psi_s(B)\coloneqq \sigma_{G[V\setminus B]}(s)$. 
Although minimizing $\psi_s(B)$ is equivalent to maximizing $D_s(B)$, a multiplicative estimation guarantee for $\psi_s(B)$ does not translate through this subtraction into the claimed multiplicative guarantee for $D_s(B)$. Consequently, the approximation factor derived in prior work for the final solution is not supported by the stated estimation event. A counterexample is given below.

\begin{example}
To isolate the issue in the final candidate-selection step, we consider a special case in which both bounding problems are solved exactly, so $\alpha_L=\alpha_U=1$. We further assume that the lower and upper bounds are tight at the same optimal solution $B_1$, such that $B_1=B_L=B_U=B_L^\circ=B_U^\circ$ and $\underline{D_s}(B_1)=D_s(B_1)=\overline{D_s}(B_1)$. Then, the claimed guarantee is $D_s(B_1) \ge (1-\gamma)/(1+\gamma)\cdot D_s(B^\circ)$ \cite{sandimin2024VLDB}. These simplifications only strengthen the setting and therefore do not affect the validity of the counterexample. 

Let $\psi_s(\emptyset)=100$, $\gamma=0.1$, and $D_s(B_1)=10$, which gives $\psi_s(B_1)=90$. Consider another candidate $B_2$ with $D_s(B_2)=1$ and $\psi_s(B_2)=99$. The estimates $\widehat{\psi}_s(B_1)=99$ and $\widehat{\psi}_s(B_2)=89.1$ both satisfy the stated relative-error guarantee, but \sandimin returns $B_2$. The claimed guarantee then requires $D_s(B_2)\ge (1-\gamma)/(1+\gamma)\cdot D_s(B^\circ)\approx8.18$, which contradicts $D_s(B_2)=1$. Thus, the guarantee can fail even when the bounding problems are solved exactly, both sandwich bounds are tight at the optimum, and all influence estimates satisfy their relative-error guarantees.
\end{example}

\vspace{-1mm}
To address this issue, we revise the guarantee and establish the following theorem. 
\begin{theorem}
\label{thm:approx}
\vspace{-1mm}
Let $B^\circ, B_L^\circ$ and $B_U^\circ$ be the optimal blocker sets for $D_s(\cdot)$, $\underline{D_s}(\cdot)$ and $\overline{D_s}(\cdot)$, respectively.
Suppose $B_L$ and $B_U$ satisfy
$
\underline{D_s}(B_L)
\ge \alpha_L\underline{D_s}(B_L^\circ)
$
and
$
\overline{D_s}(B_U)
\ge \alpha_U\overline{D_s}(B_U^\circ)
$
with probability at least $1-\delta$,
respectively, where $0<\alpha_L,\alpha_U\le1$. Let $C=\{B_L,B_H,B_U\}$, $\widehat{\psi}_s(B)$ be a $(\gamma,\delta)$-estimate of $\psi_s(B)$ for each $B\in C$, and $B^\ast$ be the solution returned by the sandwich algorithm. With probability at least
$1-5\delta$,
\begin{small}
    $$
\psi_s(B^\ast)
\le \frac{1+\gamma}{1-\gamma}
\left[
1+(1-\eta)
\frac{D_s(B^\circ)}{\psi_s(B^\circ)}
\right] \,\psi_s(B^\circ),
$$
\end{small}
where $\eta
=
\max\left\{
\alpha_L
\frac{\underline{D_s}(B_L^\circ)}{D_s(B^\circ)},
\;
\alpha_U
\frac{D_s(B_U)}{\overline{D_s}(B_U)}
\right\}$.
\end{theorem}


\section{Experiments}\label{sec:exp}
This section evaluates the empirical performance of the proposed algorithms. All experiments are conducted on a linux machine with Intel Xeon(R) 8377C@3.0GHz and 512GB RAM. All methods are implemented by C++ with O3 optimization. 
Our code will be released upon acceptance. Additional evaluations are given in Appendix \ref{app:exp}.

\subsection{Experiment Settings}
\textbf{Datasets.}
Our experiments are conducted on 10 datasets, whose details are summarized in Table \ref{table:datasets}. All datasets are publicly available \cite{snapnets, Kwak10www}. Among them, Twitter, with over $1.5$ billion edges, is one of the largest datasets used in influence analysis.

\spara{Algorithms}
We implement and evaluate the following algorithms.
\begin{itemize}[leftmargin=2em,topsep=0em]
    \item Sandwich-based: \ours, \sandimin \cite{sandimin2024VLDB} and \cbfm \cite{wang2025time}.
    \item Greedy-based: \ourg, \ag \cite{xie2023minimizing} and \gr \cite{xie2023minimizing}.
    \vspace{-1mm}
\end{itemize}

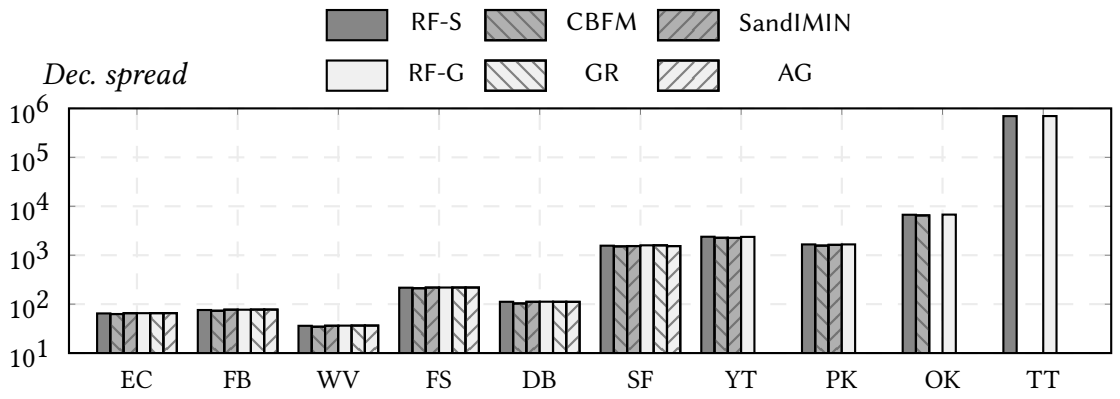
\begin{figure}[!t]
\centering
\begin{tikzpicture}
\begin{axis}[
    ybar,
    area legend/.style={
        legend image code/.code={
            \draw[#1] (0cm,-0.1cm) rectangle (0.4cm,0.1cm);
        }
    },
    bar width=2.5pt,
    width=\columnwidth,
    height=3.2cm,
    xmin=1,
    xmax=10,
    ymode=log,
    log basis y=10,
    log origin=infty,
    ymin=10,
    ymax=1000000,
    enlarge x limits=0.075,
    enlarge y limits=false,
    clip=true,
    tick align=inside,
    tickwidth=1pt,
    major tick length=1.2pt,
    xtick={1,2,3,4,5,6,7,8,9,10},
    xticklabels={EC,FB,WV,FS,DB,SF,YT,PK,OK,TT},
    x tick label style={font=\tiny},
    y tick label style={font=\tiny},
    ylabel={\em Dec. spread},
    every axis y label/.style={at={(current axis.north west)},right=3mm,above=0mm},
    label style={font=\scriptsize},
    ytick={10,100,1000,10000,100000,1000000},
    yticklabels={$10^{1}$,$10^{2}$,$10^{3}$,$10^{4}$,$10^{5}$,$10^{6}$},
    ytickmin=10,
    ytickmax=1000000,
    minor y tick num=0,
    log ticks with fixed point,
    invoke before ticks/.code={%
        \pgfkeys{/pgfplots/ytick={10,100,1000,10000,100000,1000000}}%
    },
    legend style={at={(0.5,1.02)},anchor=south,legend columns=3,font=\tiny,draw=none,fill=none,column sep=0.35em,row sep=0.12cm,nodes={inner sep=0.5pt}},
    grid=major,
    grid style={dashed,gray!15},
    every axis plot/.append style={draw=black},
]

\addplot[forget plot,fill=gray!95,draw=black,bar shift=-6.25pt]
    coordinates {(1,64.601) (2,75.900) (3,36.073) (4,216.651) (5,111.677) (6,1564.265) (7,2383.284) (8,1661.487) (9,6708.693) (10,695152.700)};
\addplot[forget plot,fill=gray!62,bar shift=-3.75pt,postaction={pattern=north west lines,pattern color=black!55}]
    coordinates {(1,62.767) (2,73.220) (3,34.522) (4,211.433) (5,103.280) (6,1514.752) (7,2268.187) (8,1570.685) (9,6508.740) (10,nan)};
\addplot[forget plot,fill=gray!62,bar shift=-1.25pt,postaction={pattern=north east lines,pattern color=black!55}]
    coordinates {(1,65.341) (2,77.027) (3,36.157) (4,217.983) (5,111.486) (6,1538.343) (7,2252.611) (8,1626.871) (9,nan) (10,nan)};
\addplot[forget plot,fill=gray!12,draw=black,bar shift=1.25pt]
    coordinates {(1,65.381) (2,76.965) (3,36.381) (4,218.563) (5,112.166) (6,1592.295) (7,2366.189) (8,1662.721) (9,6755.863) (10,697231.900)};
\addplot[forget plot,fill=gray!12,bar shift=3.75pt,postaction={pattern=north west lines,pattern color=black!50}]
    coordinates {(1,65.431) (2,77.381) (3,36.493) (4,218.728) (5,111.527) (6,1591.733) (7,nan) (8,nan) (9,nan) (10,nan)};
\addplot[forget plot,fill=gray!12,bar shift=6.25pt,postaction={pattern=north east lines,pattern color=black!50}]
    coordinates {(1,65.482) (2,77.449) (3,36.510) (4,218.700) (5,111.309) (6,1535.444) (7,nan) (8,nan) (9,nan) (10,nan)};
\addlegendimage{area legend,fill=gray!95,draw=black}
\addlegendentry{\ours}
\addlegendimage{area legend,fill=gray!62,draw=black,postaction={pattern=north west lines,pattern color=black!55}}
\addlegendentry{\cbfm}
\addlegendimage{area legend,fill=gray!62,draw=black,postaction={pattern=north east lines,pattern color=black!55}}
\addlegendentry{\sandimin}
\addlegendimage{area legend,fill=gray!12,draw=black}
\addlegendentry{\ourg}
\addlegendimage{area legend,fill=gray!12,draw=black,postaction={pattern=north west lines,pattern color=black!50}}
\addlegendentry{\gr}
\addlegendimage{area legend,fill=gray!12,draw=black,postaction={pattern=north east lines,pattern color=black!50}}
\addlegendentry{\ag}
\end{axis}
\end{tikzpicture}
\vspace{-4mm}
\caption{Dec. spread on ten datasets ($|S|{=}10$, $k{=}100$).}
\label{fig:dataset_reduced_spread_bar}
\end{figure}

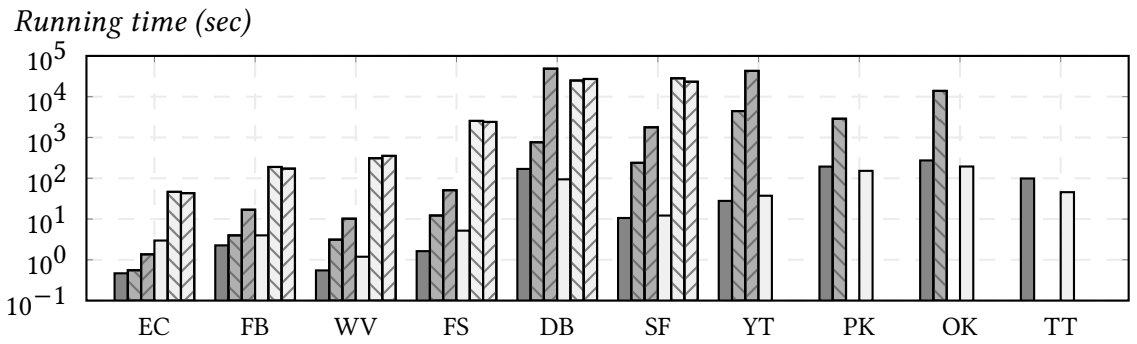
\begin{figure}[!t]
\centering
\begin{tikzpicture}
\begin{axis}[
    ybar,
    bar width=2.5pt,
    width=\columnwidth,
    height=3.2cm,
    xmin=1,
    xmax=10,
    ymode=log,
    log basis y=10,
    log origin=infty,
    ymin=0.1,
    ymax=100000,
    enlarge x limits=0.075,
    enlarge y limits=false,
    clip=true,
    tick align=inside,
    tickwidth=1pt,
    major tick length=1.2pt,
    xtick={1,2,3,4,5,6,7,8,9,10},
    xticklabels={EC,FB,WV,FS,DB,SF,YT,PK,OK,TT},
    x tick label style={font=\tiny},
    y tick label style={font=\tiny},
    ylabel={\em Running time (sec)},
    every axis y label/.style={at={(current axis.north west)},right=3mm,above=0mm},
    label style={font=\scriptsize},
    ytick={0.1,1,10,100,1000,10000,100000},
    yticklabels={$10^{-1}$,$10^{0}$,$10^{1}$,$10^{2}$,$10^{3}$,$10^{4}$,$10^{5}$},
    ytickmin=0.1,
    ytickmax=100000,
    minor y tick num=0,
    log ticks with fixed point,
    invoke before ticks/.code={%
        \pgfkeys{/pgfplots/ytick={0.1,1,10,100,1000,10000,100000}}%
    },
    grid=major,
    grid style={dashed,gray!15},
    every axis plot/.append style={draw=black},
]

\addplot[forget plot,fill=gray!95,draw=black,bar shift=-6.25pt]
    coordinates {(1,0.467) (2,2.261) (3,0.550) (4,1.632) (5,169.341) (6,10.608) (7,27.848) (8,193.211) (9,273.715) (10,98.726)};
\addplot[forget plot,fill=gray!62,bar shift=-3.75pt,postaction={pattern=north west lines,pattern color=black!55}]
    coordinates {(1,0.555) (2,3.982) (3,3.124) (4,12.204) (5,762.915) (6,238.854) (7,4437.701) (8,2879.502) (9,13872.170) (10,nan)};
\addplot[forget plot,fill=gray!62,bar shift=-1.25pt,postaction={pattern=north east lines,pattern color=black!55}]
    coordinates {(1,1.362) (2,16.919) (3,10.191) (4,50.897) (5,48636.720) (6,1777.715) (7,42914.970) (8,nan) (9,nan) (10,nan)};
\addplot[forget plot,fill=gray!12,draw=black,bar shift=1.25pt]
    coordinates {(1,2.973) (2,3.978) (3,1.191) (4,5.189) (5,94.088) (6,12.176) (7,37.293) (8,151.918) (9,194.103) (10,45.573)};
\addplot[forget plot,fill=gray!12,bar shift=3.75pt,postaction={pattern=north west lines,pattern color=black!50}]
    coordinates {(1,46.394) (2,189.159) (3,309.932) (4,2547.315) (5,24913.880) (6,28277.810) (7,nan) (8,nan) (9,nan) (10,nan)};
\addplot[forget plot,fill=gray!12,bar shift=6.25pt,postaction={pattern=north east lines,pattern color=black!50}]
    coordinates {(1,43.145) (2,172.012) (3,353.587) (4,2402.740) (5,27190.030) (6,23274.140) (7,nan) (8,nan) (9,nan) (10,nan)};
\end{axis}
\end{tikzpicture}
\vspace{-4mm}
\caption{Running time on ten datasets ($|S|{=}10$, $k{=}100$).}
\label{fig:dataset_solvetime_bar}
\end{figure}
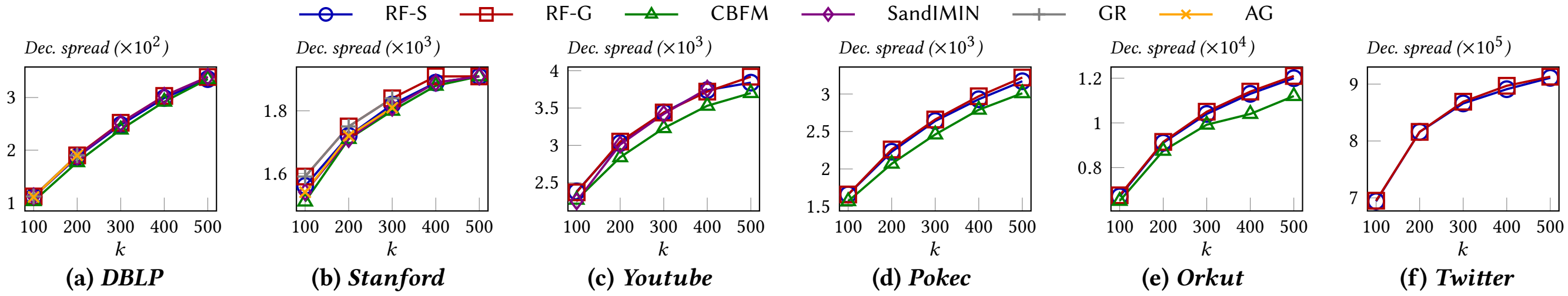
\begin{figure*}[!t]
\centering
\begin{small}

\pgfplotsset{
  ksweepbase/.style={
    width=0.21\linewidth,
    height=0.18\linewidth,
    xmin=80, xmax=520,
    xtick={100,200,300,400,500},
    scaled y ticks=false,
    every axis y label/.style={at={(current axis.north west)},right=8mm,above=0mm},
    every axis x label/.style={at={(current axis.south)},right=0mm,above=-6mm},
    label style={font=\scriptsize},
    tick label style={font=\scriptsize},
    tick pos=left,
  },
  ksweeptime/.style={
    ksweepbase,
  },
}

\begin{tikzpicture}
\begin{axis}[
  hide axis,
  scale only axis,
  width=0.88\textwidth,
  height=0.45cm,
  xmin=0, xmax=1,
  ymin=0, ymax=1,
  legend columns=6,
  legend style={
    draw=none,
    fill=none,
    font=\footnotesize,
    at={(0.5,0.5)},
    anchor=center,
    column sep=1.0em,
  },
]
\addlegendimage{line width=0.25mm,color=blue!70!black,mark=o, mark size=2pt}
\addlegendentry{\ours}
\addlegendimage{line width=0.25mm,color=red!70!black,mark=square, mark size=2pt}
\addlegendentry{\ourg}
\addlegendimage{line width=0.25mm,color=green!50!black,mark=triangle, mark size=2pt}
\addlegendentry{\cbfm}
\addlegendimage{line width=0.25mm,color=violet,mark=diamond, mark size=2pt}
\addlegendentry{\sandimin}
\addlegendimage{line width=0.25mm,color=gray,mark={+}, mark size=2pt}
\addlegendentry{\gr}
\addlegendimage{line width=0.25mm,color=orange,mark={x}, mark size=2pt}
\addlegendentry{\ag}
\end{axis}
\end{tikzpicture}
\par\vspace{-\lineskip}
\vspace{-1mm}
\noindent
\subfloat[{\em DBLP}]{{
\begin{tikzpicture}[scale=1]
    \begin{axis}[ksweepbase, xlabel={\em $k$}, ylabel={\em Dec. spread ($\times 10^{2}$)}, ymin=0.844, ymax=3.58]
    \addplot[line width=0.25mm,color=blue!70!black,mark=o, mark size=2.5]
        plot coordinates {
(100,1.11)
(200,1.87)
(300,2.48)
(400,2.99)
(500,3.35)
        };
    \addplot[line width=0.25mm,color=red!70!black,mark=square, mark size=2.5]
        plot coordinates {
(100,1.12)
(200,1.90)
(300,2.52)
(400,3.03)
(500,3.39)
        };
    \addplot[line width=0.25mm,color=green!50!black,mark=triangle, mark size=2.5]
        plot coordinates {
(100,1.03)
(200,1.77)
(300,2.39)
(400,2.92)
(500,3.35)
        };
    \addplot[line width=0.25mm,color=violet,mark=diamond, mark size=2.5]
        plot coordinates {
(100,1.12)
(200,1.88)
(300,2.51)
(400,3.03)
(500,3.39)
        };
    \addplot[line width=0.25mm,color=gray,mark={+}, mark size=2.5]
        plot coordinates {
(100,1.12)
(200,1.90)
        };
    \addplot[line width=0.25mm,color=orange,mark={x}, mark size=2.5]
        plot coordinates {
(100,1.11)
(200,1.90)
        };
    \end{axis}
\end{tikzpicture}%
}}%
\hfill
\subfloat[{\em Stanford}]{{
\begin{tikzpicture}[scale=1]
    \begin{axis}[ksweepbase, xlabel={\em $k$}, ylabel={\em Dec. spread ($\times 10^{3}$)}, ymin=1.48, ymax=1.94]
    \addplot[line width=0.25mm,color=blue!70!black,mark=o, mark size=2.5]
        plot coordinates {
(100,1.56)
(200,1.72)
(300,1.82)
(400,1.89)
(500,1.91)
        };
    \addplot[line width=0.25mm,color=red!70!black,mark=square, mark size=2.5]
        plot coordinates {
(100,1.59)
(200,1.75)
(300,1.84)
(400,1.91)
(500,1.91)
        };
    \addplot[line width=0.25mm,color=green!50!black,mark=triangle, mark size=2.5]
        plot coordinates {
(100,1.51)
(200,1.71)
(300,1.80)
(400,1.88)
(500,1.91)
        };
    \addplot[line width=0.25mm,color=violet,mark=diamond, mark size=2.5]
        plot coordinates {
(100,1.54)
(200,1.71)
(300,1.81)
(400,1.89)
(500,1.91)
        };
    \addplot[line width=0.25mm,color=gray,mark={+}, mark size=2.5]
        plot coordinates {
(100,1.59)
(200,1.75)
(300,1.84)
        };
    \addplot[line width=0.25mm,color=orange,mark={x}, mark size=2.5]
        plot coordinates {
(100,1.54)
(200,1.72)
(300,1.81)
        };
    \end{axis}
\end{tikzpicture}%
}}%
\hfill
\subfloat[{\em Youtube}]{{
\begin{tikzpicture}[scale=1]
    \begin{axis}[ksweepbase, xlabel={\em $k$}, ylabel={\em Dec. spread ($\times 10^{3}$)}, ymin=2.12, ymax=4.05]
    \addplot[line width=0.25mm,color=blue!70!black,mark=o, mark size=2.5]
        plot coordinates {
(100,2.38)
(200,3.03)
(300,3.44)
(400,3.74)
(500,3.84)
        };
    \addplot[line width=0.25mm,color=red!70!black,mark=square, mark size=2.5]
        plot coordinates {
(100,2.37)
(200,3.05)
(300,3.44)
(400,3.72)
(500,3.92)
        };
    \addplot[line width=0.25mm,color=green!50!black,mark=triangle, mark size=2.5]
        plot coordinates {
(100,2.27)
(200,2.84)
(300,3.23)
(400,3.53)
(500,3.70)
        };
    \addplot[line width=0.25mm,color=violet,mark=diamond, mark size=2.5]
        plot coordinates {
(100,2.25)
(200,3.01)
(300,3.42)
(400,3.76)
        };
    \end{axis}
\end{tikzpicture}%
}}%
\hfill
\subfloat[{\em Pokec}]{{
\begin{tikzpicture}[scale=1]
    \begin{axis}[ksweepbase, xlabel={\em $k$}, ylabel={\em Dec. spread ($\times 10^{3}$)}, ymin=1.44, ymax=3.36]
    \addplot[line width=0.25mm,color=blue!70!black,mark=o, mark size=2.5]
        plot coordinates {
(100,1.66)
(200,2.23)
(300,2.64)
(400,2.93)
(500,3.17)
        };
    \addplot[line width=0.25mm,color=red!70!black,mark=square, mark size=2.5]
        plot coordinates {
(100,1.66)
(200,2.26)
(300,2.66)
(400,2.97)
(500,3.22)
        };
    \addplot[line width=0.25mm,color=green!50!black,mark=triangle, mark size=2.5]
        plot coordinates {
(100,1.57)
(200,2.07)
(300,2.46)
(400,2.79)
(500,3.01)
        };
    \end{axis}
\end{tikzpicture}%
}}%
\hfill
\subfloat[{\em Orkut}]{{
\begin{tikzpicture}[scale=1]
    \begin{axis}[ksweepbase, xlabel={\em $k$}, ylabel={\em Dec. spread ($\times 10^{4}$)}, ymin=0.606, ymax=1.25]
    \addplot[line width=0.25mm,color=blue!70!black,mark=o, mark size=2.5]
        plot coordinates {
(100,0.671)
(200,0.911)
(300,1.04)
(400,1.13)
(500,1.20)
        };
    \addplot[line width=0.25mm,color=red!70!black,mark=square, mark size=2.5]
        plot coordinates {
(100,0.676)
(200,0.915)
(300,1.05)
(400,1.14)
(500,1.21)
        };
    \addplot[line width=0.25mm,color=green!50!black,mark=triangle, mark size=2.5]
        plot coordinates {
(100,0.651)
(200,0.875)
(300,0.992)
(400,1.04)
(500,1.12)
        };
    \end{axis}
\end{tikzpicture}%
}}%
\hfill
\subfloat[{\em Twitter}]{{
\begin{tikzpicture}[scale=1]
    \begin{axis}[ksweepbase, xlabel={\em $k$}, ylabel={\em Dec. spread ($\times 10^{5}$)}, ymin=6.77, ymax=9.30]
    \addplot[line width=0.25mm,color=blue!70!black,mark=o, mark size=2.5]
        plot coordinates {
(100,6.94)
(200,8.16)
(300,8.66)
(400,8.91)
(500,9.11)
        };
    \addplot[line width=0.25mm,color=red!70!black,mark=square, mark size=2.5]
        plot coordinates {
(100,6.95)
(200,8.16)
(300,8.69)
(400,8.97)
(500,9.13)
        };
    \end{axis}
\end{tikzpicture}%
}}%
\end{small}
\vspace{-3mm}
\caption{Dec. spread vs.\ blocking budget $k$ ($|S|{=}10$).}
\label{fig:varying_k_reduced_spread}
\end{figure*}
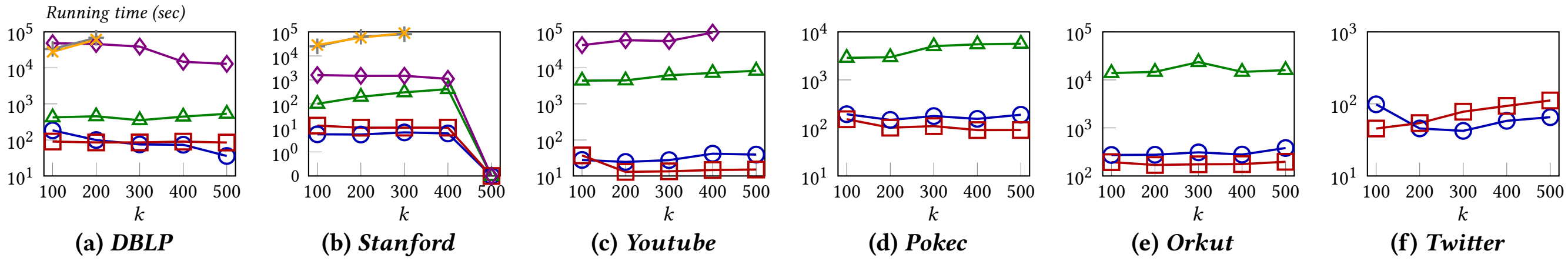
\begin{figure*}[!t]
\centering
\begin{small}

\pgfplotsset{
  ksweepbase/.style={
    width=0.21\linewidth,
    height=0.18\linewidth,
    xmin=80, xmax=520,
    xtick={100,200,300,400,500},
    scaled y ticks=false,
    every axis y label/.style={at={(current axis.north west)},right=8mm,above=0mm},
    every axis x label/.style={at={(current axis.south)},right=0mm,above=-6mm},
    label style={font=\scriptsize},
    tick label style={font=\scriptsize},
    tick pos=left,
  },
  ksweeptime/.style={
    ksweepbase,
  },
}

\par\vspace{-\lineskip}
\vspace{-2mm}
\noindent
\subfloat[{\em DBLP}]{{
\begin{tikzpicture}[scale=1]
    \begin{axis}[ksweeptime, xlabel={\em $k$}, ylabel={\em Running time (sec)}, ymode=log, log basis y={10}, ymin=10.00, ymax=100000, ytick={10,100,1000,10000,100000}, yticklabels={$10^{1}$,$10^{2}$,$10^{3}$,$10^{4}$,$10^{5}$}]
    \addplot[line width=0.25mm,color=blue!70!black,mark=o, mark size=2.5]
        plot coordinates {
(100,184.45)
(200,99.43)
(300,74.99)
(400,73.58)
(500,35.93)
        };
    \addplot[line width=0.25mm,color=red!70!black,mark=square, mark size=2.5]
        plot coordinates {
(100,90.22)
(200,85.26)
(300,85.38)
(400,89.88)
(500,84.80)
        };
    \addplot[line width=0.25mm,color=green!50!black,mark=triangle, mark size=2.5]
        plot coordinates {
(100,423.04)
(200,453.94)
(300,352.51)
(400,444.34)
(500,532.61)
        };
    \addplot[line width=0.25mm,color=violet,mark=diamond, mark size=2.5]
        plot coordinates {
(100,48557)
(200,46085)
(300,39019)
(400,14767)
(500,12962)
        };
    \addplot[line width=0.25mm,color=gray,mark={+}, mark size=2.5]
        plot coordinates {
(100,33554)
(200,68679)
        };
    \addplot[line width=0.25mm,color=orange,mark={x}, mark size=2.5]
        plot coordinates {
(100,28034)
(200,61125)
        };
    \end{axis}
\end{tikzpicture}%
}}%
\hfill
\subfloat[{\em Stanford}]{{
\begin{tikzpicture}[scale=1]
    \begin{axis}[ksweeptime, xlabel={\em $k$}, ymode=log, log basis y={10}, ymin=0.100, ymax=100000, ytick={0.1,1,10,100,1000,10000,100000}, yticklabels={0,$10^{0}$,$10^{1}$,$10^{2}$,$10^{3}$,$10^{4}$,$10^{5}$}]
    \addplot[line width=0.25mm,color=blue!70!black,mark=o, mark size=2.5]
        plot coordinates {
(100,5.44)
(200,5.32)
(300,6.52)
(400,5.91)
(500,0.100)
        };
    \addplot[line width=0.25mm,color=red!70!black,mark=square, mark size=2.5]
        plot coordinates {
(100,12.51)
(200,10.25)
(300,10.31)
(400,10.29)
(500,0.100)
        };
    \addplot[line width=0.25mm,color=green!50!black,mark=triangle, mark size=2.5]
        plot coordinates {
(100,101.08)
(200,197.25)
(300,303.83)
(400,412.68)
(500,0.100)
        };
    \addplot[line width=0.25mm,color=violet,mark=diamond, mark size=2.5]
        plot coordinates {
(100,1594.5)
(200,1474.8)
(300,1482.9)
(400,1109.7)
(500,0.100)
        };
    \addplot[line width=0.25mm,color=gray,mark={+}, mark size=2.5]
        plot coordinates {
(100,24985)
(200,63240)
(300,80302)
        };
    \addplot[line width=0.25mm,color=orange,mark={x}, mark size=2.5]
        plot coordinates {
(100,28473)
(200,57527)
(300,88806)
        };
    \end{axis}
\end{tikzpicture}%
}}%
\hfill
\subfloat[{\em Youtube}]{{
\begin{tikzpicture}[scale=1]
    \begin{axis}[ksweeptime, xlabel={\em $k$}, ymode=log, log basis y={10}, ymin=10.00, ymax=100000, ytick={10,100,1000,10000,100000}, yticklabels={$10^{1}$,$10^{2}$,$10^{3}$,$10^{4}$,$10^{5}$}]
    \addplot[line width=0.25mm,color=blue!70!black,mark=o, mark size=2.5]
        plot coordinates {
(100,27.85)
(200,24.53)
(300,27.53)
(400,41.51)
(500,39.23)
        };
    \addplot[line width=0.25mm,color=red!70!black,mark=square, mark size=2.5]
        plot coordinates {
(100,37.29)
(200,12.99)
(300,13.46)
(400,14.64)
(500,15.08)
        };
    \addplot[line width=0.25mm,color=green!50!black,mark=triangle, mark size=2.5]
        plot coordinates {
(100,4437.7)
(200,4498.3)
(300,6233.1)
(400,7263.6)
(500,8339.0)
        };
    \addplot[line width=0.25mm,color=violet,mark=diamond, mark size=2.5]
        plot coordinates {
(100,42915)
(200,58807)
(300,55752)
(400,95683)
        };
    \end{axis}
\end{tikzpicture}%
}}%
\hfill
\subfloat[{\em Pokec}]{{
\begin{tikzpicture}[scale=1]
    \begin{axis}[ksweeptime, xlabel={\em $k$}, ymode=log, log basis y={10}, ymin=10.00, ymax=10000, ytick={10,100,1000,10000}, yticklabels={$10^{1}$,$10^{2}$,$10^{3}$,$10^{4}$}]
    \addplot[line width=0.25mm,color=blue!70!black,mark=o, mark size=2.5]
        plot coordinates {
(100,193.21)
(200,147.10)
(300,176.62)
(400,154.56)
(500,188.27)
        };
    \addplot[line width=0.25mm,color=red!70!black,mark=square, mark size=2.5]
        plot coordinates {
(100,151.92)
(200,101.22)
(300,109.05)
(400,90.26)
(500,90.61)
        };
    \addplot[line width=0.25mm,color=green!50!black,mark=triangle, mark size=2.5]
        plot coordinates {
(100,2879.5)
(200,2972.2)
(300,5043.3)
(400,5514.7)
(500,5660.0)
        };
    \end{axis}
\end{tikzpicture}%
}}%
\hfill
\subfloat[{\em Orkut}]{{
\begin{tikzpicture}[scale=1]
    \begin{axis}[ksweeptime, xlabel={\em $k$}, ymode=log, log basis y={10}, ymin=100.00, ymax=100000, ytick={100,1000,10000,100000}, yticklabels={$10^{2}$,$10^{3}$,$10^{4}$,$10^{5}$}]
    \addplot[line width=0.25mm,color=blue!70!black,mark=o, mark size=2.5]
        plot coordinates {
(100,273.71)
(200,276.49)
(300,310.37)
(400,279.06)
(500,382.03)
        };
    \addplot[line width=0.25mm,color=red!70!black,mark=square, mark size=2.5]
        plot coordinates {
(100,194.10)
(200,169.59)
(300,175.10)
(400,176.57)
(500,197.58)
        };
    \addplot[line width=0.25mm,color=green!50!black,mark=triangle, mark size=2.5]
        plot coordinates {
(100,13872)
(200,14705)
(300,23487)
(400,14709)
(500,15980)
        };
    \end{axis}
\end{tikzpicture}%
}}%
\hfill
\subfloat[{\em Twitter}]{{
\begin{tikzpicture}[scale=1]
    \begin{axis}[ksweeptime, xlabel={\em $k$}, ymode=log, log basis y={10}, ymin=10.00, ymax=1000.0, ytick={10,100,1000}, yticklabels={$10^{1}$,$10^{2}$,$10^{3}$}]
    \addplot[line width=0.25mm,color=blue!70!black,mark=o, mark size=2.5]
        plot coordinates {
(100,98.73)
(200,45.67)
(300,42.28)
(400,58.26)
(500,65.46)
        };
    \addplot[line width=0.25mm,color=red!70!black,mark=square, mark size=2.5]
        plot coordinates {
(100,45.57)
(200,54.20)
(300,77.98)
(400,93.88)
(500,111.65)
        };
    \end{axis}
\end{tikzpicture}%
}}%
\end{small}
\vspace{-3mm}
\caption{Running time vs.\ blocking budget $k$ ($|S|{=}10$).}
\label{fig:varying_k_runtime}
\end{figure*}
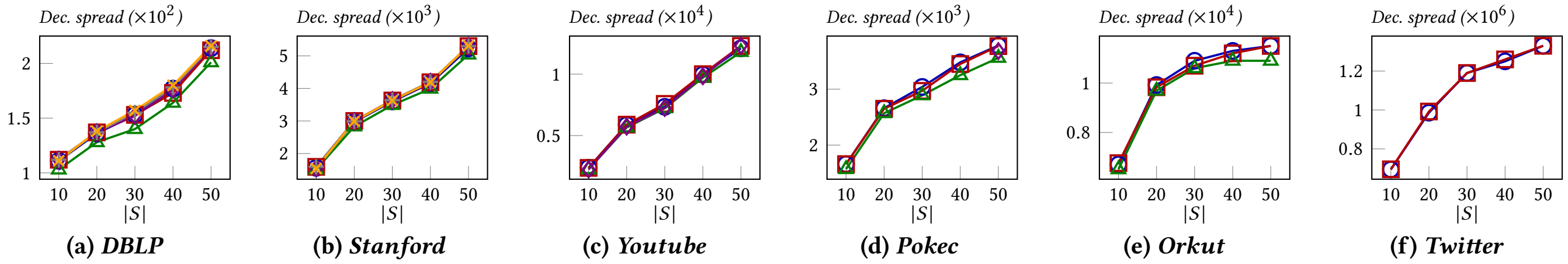
\begin{figure*}[!t]
\centering
\begin{small}

\pgfplotsset{
  ssweepbase/.style={
    width=0.21\linewidth,
    height=0.18\linewidth,
    xmin=5, xmax=55,
    xtick={10,20,30,40,50},
    scaled y ticks=false,
    every axis y label/.style={at={(current axis.north west)},right=8mm,above=0mm},
    every axis x label/.style={at={(current axis.south)},right=0mm,above=-6mm},
    label style={font=\scriptsize},
    tick label style={font=\scriptsize},
    tick pos=left,
  },
  ssweeptime/.style={
    ssweepbase,
  },
}
\par\vspace{-\lineskip}
\vspace{-2mm}
\noindent
\subfloat[{\em DBLP}]{{
\begin{tikzpicture}[scale=1]
    \begin{axis}[ssweepbase, xlabel={\em $|S|$}, ylabel={\em Dec. spread ($\times 10^{2}$)}, ymin=0.942, ymax=2.25]
    \addplot[line width=0.25mm,color=blue!70!black,mark=o, mark size=2.5]
        plot coordinates {
(10,1.11)
(20,1.36)
(30,1.53)
(40,1.77)
(50,2.14)
        };
    \addplot[line width=0.25mm,color=red!70!black,mark=square, mark size=2.5]
        plot coordinates {
(10,1.12)
(20,1.37)
(30,1.53)
(40,1.73)
(50,2.12)
        };
    \addplot[line width=0.25mm,color=green!50!black,mark=triangle, mark size=2.5]
        plot coordinates {
(10,1.03)
(20,1.28)
(30,1.40)
(40,1.64)
(50,2.01)
        };
    \addplot[line width=0.25mm,color=violet,mark=diamond, mark size=2.5]
        plot coordinates {
(10,1.12)
(20,1.37)
(30,1.52)
(40,1.76)
(50,2.14)
        };
    \addplot[line width=0.25mm,color=gray,mark={+}, mark size=2.5]
        plot coordinates {
(10,1.12)
(20,1.37)
(30,1.55)
(40,1.78)
(50,2.15)
        };
    \addplot[line width=0.25mm,color=orange,mark={x}, mark size=2.5]
        plot coordinates {
(10,1.11)
(20,1.38)
(30,1.57)
(40,1.80)
(50,2.16)
        };
    \end{axis}
\end{tikzpicture}%
}}%
\hfill
\subfloat[{\em Stanford}]{{
\begin{tikzpicture}[scale=1]
    \begin{axis}[ssweepbase, xlabel={\em $|S|$}, ylabel={\em Dec. spread ($\times 10^{3}$)}, ymin=1.21, ymax=5.61]
    \addplot[line width=0.25mm,color=blue!70!black,mark=o, mark size=2.5]
        plot coordinates {
(10,1.56)
(20,2.97)
(30,3.60)
(40,4.16)
(50,5.23)
        };
    \addplot[line width=0.25mm,color=red!70!black,mark=square, mark size=2.5]
        plot coordinates {
(10,1.59)
(20,3.00)
(30,3.63)
(40,4.19)
(50,5.30)
        };
    \addplot[line width=0.25mm,color=green!50!black,mark=triangle, mark size=2.5]
        plot coordinates {
(10,1.51)
(20,2.83)
(30,3.49)
(40,3.99)
(50,5.04)
        };
    \addplot[line width=0.25mm,color=violet,mark=diamond, mark size=2.5]
        plot coordinates {
(10,1.54)
(20,2.99)
(30,3.64)
(40,4.20)
(50,5.30)
        };
    \addplot[line width=0.25mm,color=gray,mark={+}, mark size=2.5]
        plot coordinates {
(10,1.59)
(20,2.99)
(30,3.64)
(40,4.20)
(50,5.30)
        };
    \addplot[line width=0.25mm,color=orange,mark={x}, mark size=2.5]
        plot coordinates {
(10,1.54)
(20,2.99)
(30,3.63)
(40,4.19)
(50,5.31)
        };
    \end{axis}
\end{tikzpicture}%
}}%
\hfill
\subfloat[{\em Youtube}]{{
\begin{tikzpicture}[scale=1]
    \begin{axis}[ssweepbase, xlabel={\em $|S|$}, ylabel={\em Dec. spread ($\times 10^{4}$)}, ymin=0.145, ymax=1.31]
    \addplot[line width=0.25mm,color=blue!70!black,mark=o, mark size=2.5]
        plot coordinates {
(10,0.238)
(20,0.587)
(30,0.734)
(40,0.997)
(50,1.21)
        };
    \addplot[line width=0.25mm,color=red!70!black,mark=square, mark size=2.5]
        plot coordinates {
(10,0.237)
(20,0.589)
(30,0.758)
(40,1.00)
(50,1.23)
        };
    \addplot[line width=0.25mm,color=green!50!black,mark=triangle, mark size=2.5]
        plot coordinates {
(10,0.227)
(20,0.566)
(30,0.722)
(40,0.971)
(50,1.18)
        };
    \addplot[line width=0.25mm,color=violet,mark=diamond, mark size=2.5]
        plot coordinates {
(10,0.225)
(20,0.573)
(30,0.725)
(40,0.983)
(50,1.23)
        };
    \end{axis}
\end{tikzpicture}%
}}%
\hfill
\subfloat[{\em Pokec}]{{
\begin{tikzpicture}[scale=1]
    \begin{axis}[ssweepbase, xlabel={\em $|S|$}, ylabel={\em Dec. spread ($\times 10^{3}$)}, ymin=1.39, ymax=3.95]
    \addplot[line width=0.25mm,color=blue!70!black,mark=o, mark size=2.5]
        plot coordinates {
(10,1.66)
(20,2.66)
(30,3.04)
(40,3.48)
(50,3.78)
        };
    \addplot[line width=0.25mm,color=red!70!black,mark=square, mark size=2.5]
        plot coordinates {
(10,1.66)
(20,2.65)
(30,2.97)
(40,3.45)
(50,3.77)
        };
    \addplot[line width=0.25mm,color=green!50!black,mark=triangle, mark size=2.5]
        plot coordinates {
(10,1.57)
(20,2.57)
(30,2.89)
(40,3.25)
(50,3.56)
        };
    \addplot[line width=0.25mm,color=violet,mark=diamond, mark size=2.5]
        plot coordinates {
(50,3.68)
        };
    \end{axis}
\end{tikzpicture}%
}}%
\hfill
\subfloat[{\em Orkut}]{{
\begin{tikzpicture}[scale=1]
    \begin{axis}[ssweepbase, xlabel={\em $|S|$}, ylabel={\em Dec. spread ($\times 10^{4}$)}, ymin=0.611, ymax=1.19]
    \addplot[line width=0.25mm,color=blue!70!black,mark=o, mark size=2.5]
        plot coordinates {
(10,0.671)
(20,0.992)
(30,1.09)
(40,1.13)
(50,1.15)
        };
    \addplot[line width=0.25mm,color=red!70!black,mark=square, mark size=2.5]
        plot coordinates {
(10,0.676)
(20,0.983)
(30,1.07)
(40,1.12)
(50,1.15)
        };
    \addplot[line width=0.25mm,color=green!50!black,mark=triangle, mark size=2.5]
        plot coordinates {
(10,0.651)
(20,0.969)
(30,1.06)
(40,1.09)
(50,1.09)
        };
    \end{axis}
\end{tikzpicture}%
}}%
\hfill
\subfloat[{\em Twitter}]{{
\begin{tikzpicture}[scale=1]
    \begin{axis}[ssweepbase, xlabel={\em $|S|$}, ylabel={\em Dec. spread ($\times 10^{6}$)}, ymin=0.644, ymax=1.38]
    \addplot[line width=0.25mm,color=blue!70!black,mark=o, mark size=2.5]
        plot coordinates {
(10,0.694)
(20,0.986)
(30,1.19)
(40,1.25)
(50,1.33)
        };
    \addplot[line width=0.25mm,color=red!70!black,mark=square, mark size=2.5]
        plot coordinates {
(10,0.695)
(20,0.992)
(30,1.19)
(40,1.26)
(50,1.33)
        };
    \end{axis}
\end{tikzpicture}%
}}%
\end{small}
\vspace{-4mm}
\caption{Dec. spread vs.\ rumor-set size $|S|$ ($k{=}100$).}
\label{fig:varying_s_reduced_spread}
\end{figure*}
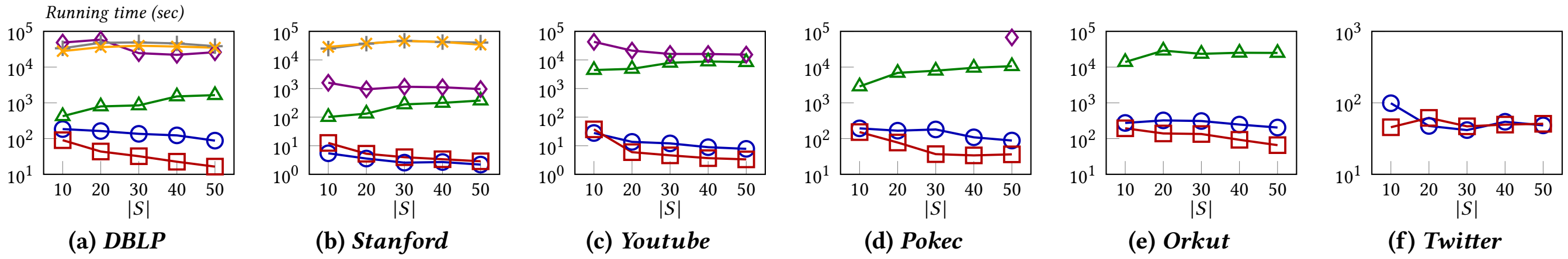
\begin{figure*}[!t]
\centering
\begin{small}

\pgfplotsset{
  ssweepbase/.style={
    width=0.21\linewidth,
    height=0.18\linewidth,
    xmin=5, xmax=55,
    xtick={10,20,30,40,50},
    scaled y ticks=false,
    every axis y label/.style={at={(current axis.north west)},right=8mm,above=0mm},
    every axis x label/.style={at={(current axis.south)},right=0mm,above=-6mm},
    label style={font=\scriptsize},
    tick label style={font=\scriptsize},
    tick pos=left,
  },
  ssweeptime/.style={
    ssweepbase,
  },
}
\par\vspace{-\lineskip}
\vspace{-2mm}
\noindent
\subfloat[{\em DBLP}]{{
\begin{tikzpicture}[scale=1]
    \begin{axis}[ssweeptime, xlabel={\em $|S|$}, ylabel={\em Running time (sec)}, ymode=log, log basis y={10}, ymin=10.00, ymax=100000, ytick={10,100,1000,10000,100000}, yticklabels={$10^{1}$,$10^{2}$,$10^{3}$,$10^{4}$,$10^{5}$}]
    \addplot[line width=0.25mm,color=blue!70!black,mark=o, mark size=2.5]
        plot coordinates {
(10,184.45)
(20,162.55)
(30,135.75)
(40,122.86)
(50,87.61)
        };
    \addplot[line width=0.25mm,color=red!70!black,mark=square, mark size=2.5]
        plot coordinates {
(10,90.22)
(20,43.48)
(30,32.11)
(40,22.51)
(50,16.42)
        };
    \addplot[line width=0.25mm,color=green!50!black,mark=triangle, mark size=2.5]
        plot coordinates {
(10,423.04)
(20,793.95)
(30,848.86)
(40,1512.3)
(50,1643.4)
        };
    \addplot[line width=0.25mm,color=violet,mark=diamond, mark size=2.5]
        plot coordinates {
(10,48557)
(20,58421)
(30,24535)
(40,22035)
(50,26076)
        };
    \addplot[line width=0.25mm,color=gray,mark={+}, mark size=2.5]
        plot coordinates {
(10,33554)
(20,47888)
(30,48994)
(40,45914)
(50,38484)
        };
    \addplot[line width=0.25mm,color=orange,mark={x}, mark size=2.5]
        plot coordinates {
(10,28034)
(20,36154)
(30,39580)
(40,37514)
(50,34857)
        };
    \end{axis}
\end{tikzpicture}%
}}%
\hfill
\subfloat[{\em Stanford}]{{
\begin{tikzpicture}[scale=1]
    \begin{axis}[ssweeptime, xlabel={\em $|S|$}, ymode=log, log basis y={10}, ymin=1.00, ymax=100000, ytick={1,10,100,1000,10000,100000}, yticklabels={$10^{0}$,$10^{1}$,$10^{2}$,$10^{3}$,$10^{4}$,$10^{5}$}]
    \addplot[line width=0.25mm,color=blue!70!black,mark=o, mark size=2.5]
        plot coordinates {
(10,5.44)
(20,3.56)
(30,2.56)
(40,2.69)
(50,2.19)
        };
    \addplot[line width=0.25mm,color=red!70!black,mark=square, mark size=2.5]
        plot coordinates {
(10,12.51)
(20,5.25)
(30,3.97)
(40,3.37)
(50,2.86)
        };
    \addplot[line width=0.25mm,color=green!50!black,mark=triangle, mark size=2.5]
        plot coordinates {
(10,101.08)
(20,132.63)
(30,279.34)
(40,315.24)
(50,381.11)
        };
    \addplot[line width=0.25mm,color=violet,mark=diamond, mark size=2.5]
        plot coordinates {
(10,1594.5)
(20,941.26)
(30,1155.2)
(40,1106.1)
(50,959.08)
        };
    \addplot[line width=0.25mm,color=gray,mark={+}, mark size=2.5]
        plot coordinates {
(10,24985)
(20,37042)
(30,46818)
(40,42167)
(50,40518)
        };
    \addplot[line width=0.25mm,color=orange,mark={x}, mark size=2.5]
        plot coordinates {
(10,28473)
(20,37338)
(30,46128)
(40,42688)
(50,34170)
        };
    \end{axis}
\end{tikzpicture}%
}}%
\hfill
\subfloat[{\em Youtube}]{{
\begin{tikzpicture}[scale=1]
    \begin{axis}[ssweeptime, xlabel={\em $|S|$}, ymode=log, log basis y={10}, ymin=1.00, ymax=100000, ytick={1,10,100,1000,10000,100000}, yticklabels={$10^{0}$,$10^{1}$,$10^{2}$,$10^{3}$,$10^{4}$,$10^{5}$}]
    \addplot[line width=0.25mm,color=blue!70!black,mark=o, mark size=2.5]
        plot coordinates {
(10,27.85)
(20,13.65)
(30,12.07)
(40,8.88)
(50,7.78)
        };
    \addplot[line width=0.25mm,color=red!70!black,mark=square, mark size=2.5]
        plot coordinates {
(10,37.29)
(20,5.96)
(30,4.61)
(40,3.68)
(50,3.33)
        };
    \addplot[line width=0.25mm,color=green!50!black,mark=triangle, mark size=2.5]
        plot coordinates {
(10,4437.7)
(20,4877.6)
(30,7944.8)
(40,8850.7)
(50,8373.7)
        };
    \addplot[line width=0.25mm,color=violet,mark=diamond, mark size=2.5]
        plot coordinates {
(10,42915)
(20,21177)
(30,16203)
(40,16136)
(50,15344)
        };
    \end{axis}
\end{tikzpicture}%
}}%
\hfill
\subfloat[{\em Pokec}]{{
\begin{tikzpicture}[scale=1]
    \begin{axis}[ssweeptime, xlabel={\em $|S|$}, ymode=log, log basis y={10}, ymin=10.00, ymax=100000, ytick={10,100,1000,10000,100000}, yticklabels={$10^{1}$,$10^{2}$,$10^{3}$,$10^{4}$,$10^{5}$}]
    \addplot[line width=0.25mm,color=blue!70!black,mark=o, mark size=2.5]
        plot coordinates {
(10,193.21)
(20,166.12)
(30,179.96)
(40,108.48)
(50,88.16)
        };
    \addplot[line width=0.25mm,color=red!70!black,mark=square, mark size=2.5]
        plot coordinates {
(10,151.92)
(20,77.61)
(30,36.71)
(40,33.86)
(50,36.23)
        };
    \addplot[line width=0.25mm,color=green!50!black,mark=triangle, mark size=2.5]
        plot coordinates {
(10,2879.5)
(20,6893.0)
(30,7929.4)
(40,9571.7)
(50,10601)
        };
    \addplot[line width=0.25mm,color=violet,mark=diamond, mark size=2.5]
        plot coordinates {
(50,67683)
        };
    \end{axis}
\end{tikzpicture}%
}}%
\hfill
\subfloat[{\em Orkut}]{{
\begin{tikzpicture}[scale=1]
    \begin{axis}[ssweeptime, xlabel={\em $|S|$}, ymode=log, log basis y={10}, ymin=10.00, ymax=100000, ytick={10,100,1000,10000,100000}, yticklabels={$10^{1}$,$10^{2}$,$10^{3}$,$10^{4}$,$10^{5}$}]
    \addplot[line width=0.25mm,color=blue!70!black,mark=o, mark size=2.5]
        plot coordinates {
(10,273.71)
(20,322.51)
(30,310.04)
(40,246.79)
(50,203.78)
        };
    \addplot[line width=0.25mm,color=red!70!black,mark=square, mark size=2.5]
        plot coordinates {
(10,194.10)
(20,139.12)
(30,134.25)
(40,92.50)
(50,65.49)
        };
    \addplot[line width=0.25mm,color=green!50!black,mark=triangle, mark size=2.5]
        plot coordinates {
(10,13872)
(20,28904)
(30,23468)
(40,25184)
(50,24894)
        };
    \end{axis}
\end{tikzpicture}%
}}%
\hfill
\subfloat[{\em Twitter}]{{
\begin{tikzpicture}[scale=1]
    \begin{axis}[ssweeptime, xlabel={\em $|S|$}, ymode=log, log basis y={10}, ymin=10.00, ymax=1000.0, ytick={10,100,1000}, yticklabels={$10^{1}$,$10^{2}$,$10^{3}$}]
    \addplot[line width=0.25mm,color=blue!70!black,mark=o, mark size=2.5]
        plot coordinates {
(10,98.73)
(20,47.48)
(30,41.57)
(40,54.36)
(50,48.37)
        };
    \addplot[line width=0.25mm,color=red!70!black,mark=square, mark size=2.5]
        plot coordinates {
(10,45.57)
(20,61.59)
(30,46.94)
(40,49.57)
(50,50.91)
        };
    \end{axis}
\end{tikzpicture}%
}}%
\end{small}
\vspace{-3mm}
\caption{Running time vs.\ rumor-set size $|S|$ ($k{=}100$).}
\label{fig:varying_s_runtime}
\end{figure*}

\spara{Parameters} The propagation probabilities of edges in Flixster are learned from actual user interaction logs \cite{barbieri2013topic}. For other datasets, following prior work \cite{chen2010scalable, huang2017revisiting, kempe2003maximizing, tang2014influence, tang2015influence, tang2018online,sandimin2024VLDB,wang2025time}, we set the propagation probability $p_{u,v}$ of each edge $\langle u,v\rangle$ as the inverse of $v$'s in-degree.
For all sandwich-based algorithms, we adopt the settings $\varepsilon=\gamma=0.1$ and $\delta=1/n$ used by \citet{wang2025time}. For \ourg, we set the number of valid samples to $H=50{,}000$, which balances solution quality and running time (see Exp-4). For \ag and \gr, we set the number of generated realizations to $10^4$, as recommended in \cite{xie2023minimizing}.
$|S|$ and $k$ are $10$ and $100$ by default, respectively.
Rumor seeds are randomly sampled from a set of $200$ most influential nodes selected by OPIM-C~\cite{tang2018online}.
We estimate the expected spread of the seeds by taking the average of their spread over $10^4$ Monte-Carlo simulations. For each setting, we repeat each algorithm $10$ times and report the average value. Runs exceeding $24$ hours are omitted.

\subsection{Results}
\textbf{Exp-1: Overall performance.}
Figure~\ref{fig:dataset_reduced_spread_bar} compares the decreased spread under the default settings. All methods achieve similar solution quality on datasets where their results are available. On the billion-scale Twitter network, only \ours and \ourg finish within the $24$-hour time limit. Therefore, the results of the other methods are omitted for this dataset.

Figure~\ref{fig:dataset_solvetime_bar} reports the running time on all ten datasets. Among the sandwich-based methods, \ours achieves speedups of $1.19\times$--$159.35\times$ over \cbfm and up to $1541.04\times$ over \sandimin when their results are available. For the greedy-based methods, \ourg is consistently faster than \gr and \ag on their common datasets, achieving speedups of up to $2322.42\times$ and $1911.48\times$, respectively. Comparing our two methods, \ours is faster on six datasets, whereas \ourg requires less time on DB, PK, OK, and TT. Both methods handle all ten datasets. On the billion-edge Twitter dataset, \ours takes about $98.73$ seconds and \ourg about $45.57$ seconds. Together, these results demonstrate substantial efficiency gains for both paradigms.

\spara{Exp-2: Vary $k$} Figure~\ref{fig:varying_k_reduced_spread} shows the decreased spread as the blocking budget $k$ varies from $100$ to $500$. The decreased spread generally increases with larger $k$, consistent with the monotonicity of $D_s(\cdot)$, and all methods achieve comparable solution quality where results are available. On Stanford, the greedy-based methods \ourg and \gr slightly outperform the sandwich-based methods at their reported budgets below $500$. Moreover, \ours and \ourg generally outperform \cbfm, with consistently greater decreased spread at every tested budget on YouTube, Pokec, and Orkut.

Figure~\ref{fig:varying_k_runtime} reports the running time with varying $k$. Several baselines cannot finish within one day, particularly on larger datasets or at larger budgets, and the corresponding results are omitted. On Stanford, the negligible running time at $k=500$ occurs because the seed set has fewer than $500$ out-neighbors, which can therefore be blocked directly without iterative selection. Excluding this trivial case, \ours consistently runs faster than the baselines, achieving speedups of up to $226.41\times$ over \cbfm and $2397.35\times$ over \sandimin. Similarly, \ourg is consistently faster than the greedy-based baselines \gr and \ag, achieving speedups of orders of magnitude. \ourg's running time remains relatively stable across $k$ on smaller datasets, demonstrating the effectiveness of sample reuse and incremental updates. On Twitter, the runtime rises at larger $k$ due to the growing number of sketch updates.

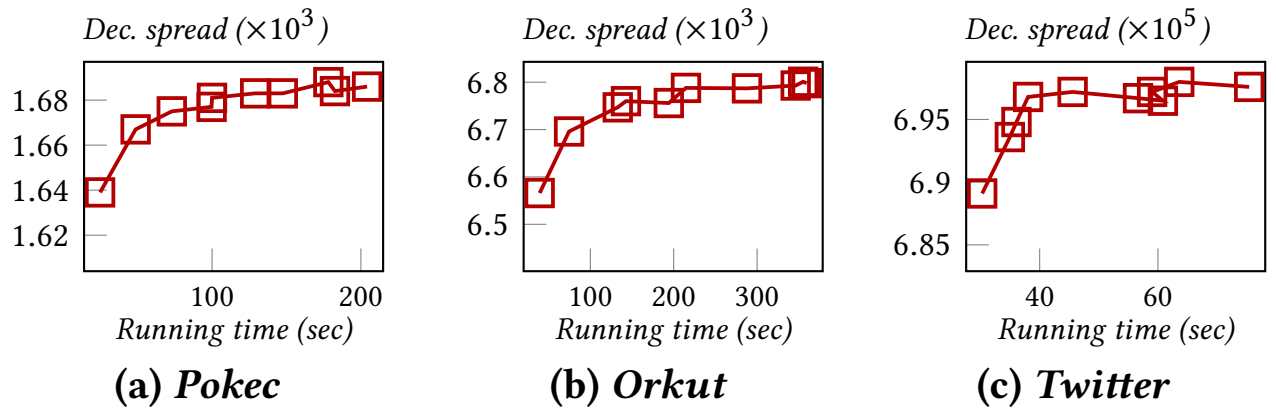
\begin{figure}[!t]
\centering
\begin{small}

\pgfplotsset{
  rfhittrade/.style={
    width=0.42\columnwidth,
    height=0.35\columnwidth,
    scaled x ticks=false,
    scaled y ticks=false,
    every axis y label/.style={at={(current axis.north west)},right=8mm,above=0mm},
    every axis x label/.style={at={(current axis.south)},right=0mm,above=-6mm},
    label style={font=\scriptsize},
    tick label style={font=\scriptsize},
    tick pos=left,
  },
}

\noindent
\subfloat[{\em Pokec}]{{
\begin{tikzpicture}[scale=1]
    \begin{axis}[rfhittrade, xlabel={\em Running time (sec)}, ylabel={\em Dec. spread ($\times 10^{3}$)}, xmin=13.99, xmax=214.93, ymin=1.604, ymax=1.697, xtick={0,100,200}, xticklabels={0,100,200}]
    \addplot[line width=0.25mm,color=red!70!black,mark=square, mark size=2.5]
        plot coordinates {
(24.75,1.639)
(48.64,1.667)
(72.94,1.675)
(99.67,1.677)
(99.95,1.681)
(128.96,1.683)
(147.52,1.683)
(178.13,1.688)
(182.57,1.684)
(204.17,1.686)
        };
    \end{axis}
\end{tikzpicture}%
}}%
\hfill
\subfloat[{\em Orkut}]{{
\begin{tikzpicture}[scale=1]
    \begin{axis}[rfhittrade, xlabel={\em Running time (sec)}, ylabel={\em Dec. spread ($\times 10^{3}$)}, xmin=20.05, xmax=378.65, ymin=6.401, ymax=6.843, xtick={0,100,200,300}, xticklabels={0,100,200,300}]
    \addplot[line width=0.25mm,color=red!70!black,mark=square, mark size=2.5]
        plot coordinates {
(39.26,6.566)
(74.52,6.696)
(132.89,6.747)
(142.74,6.760)
(194.10,6.756)
(214.71,6.788)
(287.86,6.787)
(346.27,6.793)
(355.19,6.801)
(359.44,6.798)
        };
    \end{axis}
\end{tikzpicture}%
}}%
\hfill
\subfloat[{\em Twitter}]{{
\begin{tikzpicture}[scale=1]
    \begin{axis}[rfhittrade, xlabel={\em Running time (sec)}, ylabel={\em Dec. spread ($\times 10^{5}$)}, xmin=27.57, xmax=78.14, ymin=6.829, ymax=6.996, xtick={20,40,60}, xticklabels={20,40,60}]
    \addplot[line width=0.25mm,color=red!70!black,mark=square, mark size=2.5]
        plot coordinates {
(30.28,6.891)
(34.96,6.936)
(36.08,6.948)
(38.04,6.968)
(45.57,6.972)
(56.63,6.967)
(60.84,6.965)
(59.01,6.972)
(63.60,6.980)
(75.43,6.976)
        };
    \end{axis}
\end{tikzpicture}%
}}%
\end{small}
\vspace{-3mm}
\caption{Dec. spread vs.\ running time ($k{=}100$, $|S|{=}10$).}
\label{fig:varying_rfhit_tradeoff}
\end{figure}

\spara{Exp-3: Vary $\abs{S}$} Figure~\ref{fig:varying_s_reduced_spread} shows the decreased spread as the rumor set size $|S|$ varies from $10$ to $50$, with the budget $k$ fixed at $100$. Across all six datasets at the million scale, the decreased spread generally increases with $|S|$, since a larger initial influence can yield greater blocking gains. All methods follow similar trends and achieve broadly comparable solution quality, with \cbfm slightly lower on DBLP, Pokec and Orkut.

Figure~\ref{fig:varying_s_runtime} compares the running time with varying $|S|$. We can see that both \ours and \ourg generally run faster as $|S|$ increases, with some fluctuations for \ours. This trend may be explained by increases in $\underline{D_s}(B_L^\circ)$ and $\sigma(s)$, which can reduce the sample requirement of \ours and the cost of collecting valid sketches in \ourg, respectively. In contrast, \cbfm generally become slower, widening the efficiency gap at larger seed set sizes. Both proposed methods consistently outperform the existing baselines in terms of efficiency. Across these settings, \ours and \ourg are faster than \cbfm by average speedups of $63.64\times$ and $122.73\times$, respectively. On YouTube at $\abs{S}=50$, \ours and \ourg achieve their largest speedups over \cbfm of $1076.31\times$ and $2514.62\times$, respectively. Both of our methods remain in the seconds-to-minutes range for the million-scale datasets, while others are orders of magnitude slower as $|S|$ increases. Between our two algorithms, \ourg is faster throughout the tested range on DBLP, Pokec, and Orkut, whereas \ours is consistently faster on Stanford. Their running times are comparable on Twitter.

\spara{Exp-4: Vary $H$ for \ourg} Figure~\ref{fig:varying_rfhit_tradeoff} illustrates the tradeoff between solution quality and running time for \ourg as the valid sample budget $H$ varies from $10{,}000$ to $100{,}000$. As expected, larger budgets require more time to generate and process sketches, while the decreased spread initially improves noticeably up to $H = 50{,}000$ and then largely stabilizes. For example, doubling $H$ from $50{,}000$ to $100{,}000$ increases the running time by $1.66\times$--$2.04\times$, while the relative change in decreased spread remains within $0.3\%$ on all three datasets. These diminishing gains indicate that $H = 50{,}000$ strikes a good balance between solution quality and computational cost.

\spara{Exp-5: Vary $\varepsilon$ for sandwich-based methods}
Figures~\ref{fig:varying_eps_reduced_spread} and~\ref{fig:varying_eps_runtime} show how the approximation error $\varepsilon$ affects the sandwich-based methods on Pokec, Orkut and Twitter. As $\varepsilon$ increases from $0.1$ to $0.5$, \ours\ runs $7.13\times$--$19.26\times$ faster because fewer samples are required, while its decreased spread declines by $5.37\%$--$27.11\%$. \ours remains the fastest method under all $\varepsilon$ values. The fluctuations on Orkut at large $\varepsilon$ arise because the bounding-function solutions may become notably worse than the heuristic solution, in which case the sandwich framework returns $B_H$, making the solution quality less sensitive to $\varepsilon$. \sandimin maintains a higher decreased spread than \ours for $\varepsilon\ge0.3$ on Pokec and Orkut, but at substantially higher cost. This suggests that it tends to generate more samples than the target $\varepsilon$ requires. On Twitter, \cbfm\ is reported only for $\varepsilon\ge 0.2$, with only minor increases in decreased spread and runtime as $\varepsilon$ decreases, as OPIM-style sampling yields nearly the same sample target for $\varepsilon\ge0.2$ and roughly twice as many at $\varepsilon=0.1$.


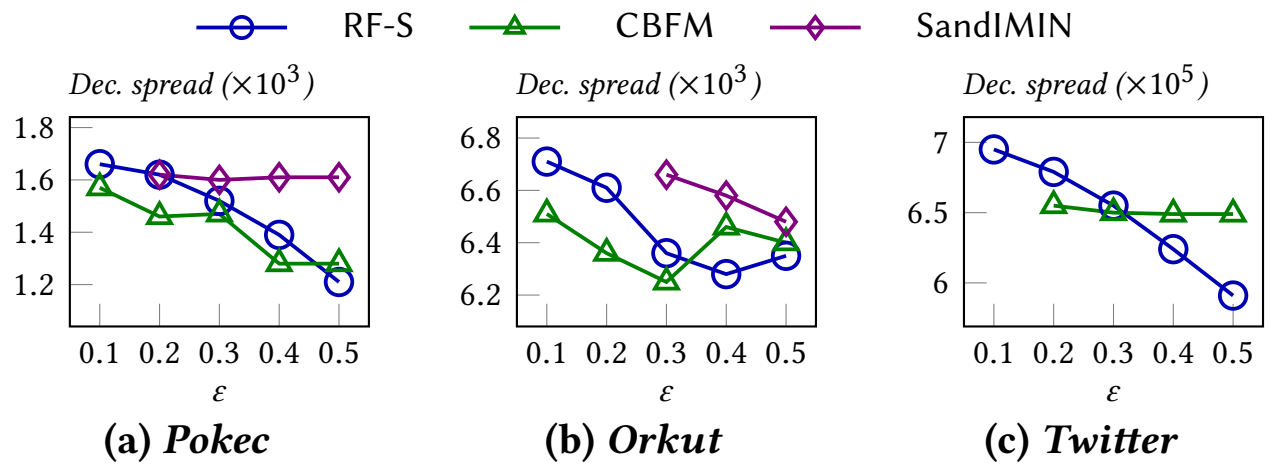
\begin{figure}[!t]
\centering
\begin{small}

\pgfplotsset{
  epssweep/.style={
    width=0.42\columnwidth,
    height=0.35\columnwidth,
    xmin=0.05, xmax=0.55,
    xtick={0.1,0.2,0.3,0.4,0.5},
    scaled x ticks=false,
    scaled y ticks=false,
    every axis y label/.style={at={(current axis.north west)},right=8mm,above=0mm},
    every axis x label/.style={at={(current axis.south)},right=0mm,above=-6mm},
    label style={font=\scriptsize},
    tick label style={font=\scriptsize},
    tick pos=left,
  },
}

\begin{tikzpicture}
\begin{axis}[
  hide axis,
  scale only axis,
  width=0.95\columnwidth,
  height=0.45cm,
  xmin=0, xmax=1,
  ymin=0, ymax=1,
  legend columns=3,
  legend style={
    draw=none,
    fill=none,
    font=\footnotesize,
    at={(0.5,0.5)},
    anchor=center,
    column sep=1.0em,
  },
]
\addlegendimage{line width=0.25mm,color=blue!70!black,mark=o, mark size=2pt}
\addlegendentry{\ours}
\addlegendimage{line width=0.25mm,color=green!50!black,mark=triangle, mark size=2pt}
\addlegendentry{\cbfm}
\addlegendimage{line width=0.25mm,color=violet,mark=diamond, mark size=2pt}
\addlegendentry{\sandimin}
\end{axis}
\end{tikzpicture}
\par\vspace{-\lineskip}
\vspace{-1mm}
\noindent
\subfloat[{\em Pokec}]{{
\begin{tikzpicture}[scale=1]
    \begin{axis}[epssweep, xlabel={\em $\varepsilon$}, ylabel={\em Dec. spread ($\times 10^{3}$)}, ymin=1.04, ymax=1.84]
    \addplot[line width=0.25mm,color=blue!70!black,mark=o, mark size=2.5]
        plot coordinates {
(0.100,1.66)
(0.200,1.62)
(0.300,1.52)
(0.400,1.39)
(0.500,1.21)
        };
    \addplot[line width=0.25mm,color=green!50!black,mark=triangle, mark size=2.5]
        plot coordinates {
(0.100,1.57)
(0.200,1.46)
(0.300,1.47)
(0.400,1.28)
(0.500,1.28)
        };
    \addplot[line width=0.25mm,color=violet,mark=diamond, mark size=2.5]
        plot coordinates {
(0.200,1.62)
(0.300,1.60)
(0.400,1.61)
(0.500,1.61)
        };
    \end{axis}
\end{tikzpicture}%
}}%
\hfill
\subfloat[{\em Orkut}]{{
\begin{tikzpicture}[scale=1]
    \begin{axis}[epssweep, xlabel={\em $\varepsilon$}, ylabel={\em Dec. spread ($\times 10^{3}$)}, ymin=6.08, ymax=6.88]
    \addplot[line width=0.25mm,color=blue!70!black,mark=o, mark size=2.5]
        plot coordinates {
(0.100,6.71)
(0.200,6.61)
(0.300,6.36)
(0.400,6.28)
(0.500,6.35)
        };
    \addplot[line width=0.25mm,color=green!50!black,mark=triangle, mark size=2.5]
        plot coordinates {
(0.100,6.51)
(0.200,6.36)
(0.300,6.25)
(0.400,6.46)
(0.500,6.40)
        };
    \addplot[line width=0.25mm,color=violet,mark=diamond, mark size=2.5]
        plot coordinates {
(0.300,6.66)
(0.400,6.58)
(0.500,6.48)
        };
    \end{axis}
\end{tikzpicture}%
}}%
\hfill
\subfloat[{\em Twitter}]{{
\begin{tikzpicture}[scale=1]
    \begin{axis}[epssweep, xlabel={\em $\varepsilon$}, ylabel={\em Dec. spread ($\times 10^{5}$)}, ymin=5.69, ymax=7.18]
    \addplot[line width=0.25mm,color=blue!70!black,mark=o, mark size=2.5]
        plot coordinates {
(0.100,6.95)
(0.200,6.79)
(0.300,6.55)
(0.400,6.24)
(0.500,5.91)
        };
    \addplot[line width=0.25mm,color=green!50!black,mark=triangle, mark size=2.5]
        plot coordinates {
(0.200,6.55)
(0.300,6.50)
(0.400,6.49)
(0.500,6.49)
        };
    \end{axis}
\end{tikzpicture}%
}}%
\end{small}
\vspace{-4mm}
\caption{Dec. spread vs.\ approximation error $\varepsilon$ ($k{=}100$, $|S|{=}10$).}
\label{fig:varying_eps_reduced_spread}
\end{figure}
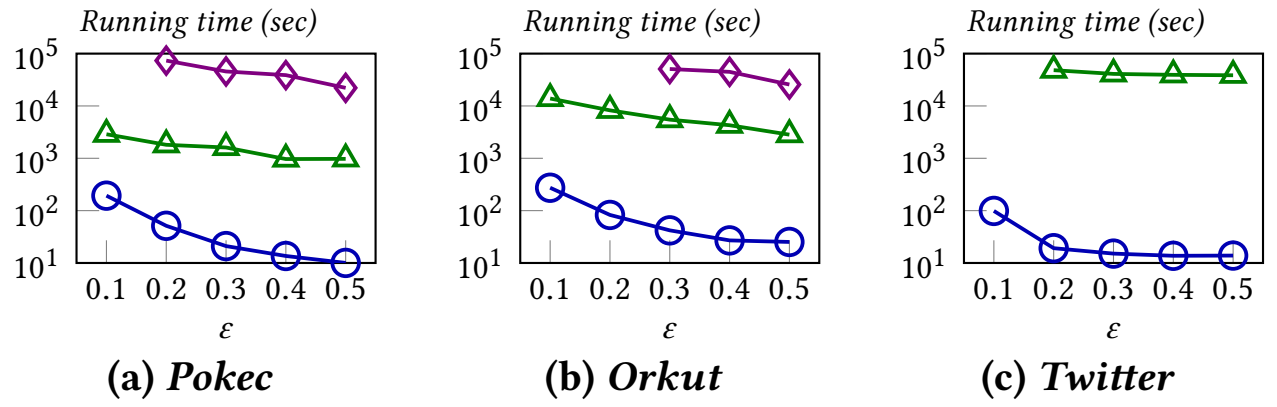
\begin{figure}[!t]
\centering
\begin{small}

\pgfplotsset{
  epssweep/.style={
    width=0.42\columnwidth,
    height=0.35\columnwidth,
    xmin=0.05, xmax=0.55,
    xtick={0.1,0.2,0.3,0.4,0.5},
    scaled x ticks=false,
    scaled y ticks=false,
    every axis y label/.style={at={(current axis.north west)},right=8mm,above=0mm},
    every axis x label/.style={at={(current axis.south)},right=0mm,above=-6mm},
    label style={font=\scriptsize},
    tick label style={font=\scriptsize},
    tick pos=left,
  },
}
\par\vspace{-\lineskip}
\vspace{-1mm}
\noindent
\subfloat[{\em Pokec}]{{
\begin{tikzpicture}[scale=1]
    \begin{axis}[epssweep, xlabel={\em $\varepsilon$}, ylabel={\em Running time (sec)}, ymode=log, log basis y={10}, ymin=10.00, ymax=100000, ytick={10,100,1000,10000,100000}, yticklabels={$10^{1}$,$10^{2}$,$10^{3}$,$10^{4}$,$10^{5}$}]
    \addplot[line width=0.25mm,color=blue!70!black,mark=o, mark size=2.5]
        plot coordinates {
(0.100,193.21)
(0.200,51.33)
(0.300,21.02)
(0.400,13.60)
(0.500,10.03)
        };
    \addplot[line width=0.25mm,color=green!50!black,mark=triangle, mark size=2.5]
        plot coordinates {
(0.100,2879.5)
(0.200,1810.6)
(0.300,1607.4)
(0.400,967.38)
(0.500,975.43)
        };
    \addplot[line width=0.25mm,color=violet,mark=diamond, mark size=2.5]
        plot coordinates {
(0.200,73507)
(0.300,45583)
(0.400,38804)
(0.500,22151)
        };
    \end{axis}
\end{tikzpicture}%
}}%
\hfill
\subfloat[{\em Orkut}]{{
\begin{tikzpicture}[scale=1]
    \begin{axis}[epssweep, xlabel={\em $\varepsilon$}, ylabel={\em Running time (sec)}, ymode=log, log basis y={10}, ymin=10.00, ymax=100000, ytick={10,100,1000,10000,100000}, yticklabels={$10^{1}$,$10^{2}$,$10^{3}$,$10^{4}$,$10^{5}$}]
    \addplot[line width=0.25mm,color=blue!70!black,mark=o, mark size=2.5]
        plot coordinates {
(0.100,273.71)
(0.200,82.75)
(0.300,42.01)
(0.400,27.01)
(0.500,25.22)
        };
    \addplot[line width=0.25mm,color=green!50!black,mark=triangle, mark size=2.5]
        plot coordinates {
(0.100,13872)
(0.200,8243.3)
(0.300,5471.4)
(0.400,4283.0)
(0.500,2828.4)
        };
    \addplot[line width=0.25mm,color=violet,mark=diamond, mark size=2.5]
        plot coordinates {
(0.300,50788)
(0.400,44821)
(0.500,25672)
        };
    \end{axis}
\end{tikzpicture}%
}}%
\hfill
\subfloat[{\em Twitter}]{{
\begin{tikzpicture}[scale=1]
    \begin{axis}[epssweep, xlabel={\em $\varepsilon$}, ylabel={\em Running time (sec)}, ymode=log, log basis y={10}, ymin=10.00, ymax=100000, ytick={10,100,1000,10000,100000}, yticklabels={$10^{1}$,$10^{2}$,$10^{3}$,$10^{4}$,$10^{5}$}]
    \addplot[line width=0.25mm,color=blue!70!black,mark=o, mark size=2.5]
        plot coordinates {
(0.100,98.73)
(0.200,19.17)
(0.300,15.10)
(0.400,13.72)
(0.500,13.85)
        };
    \addplot[line width=0.25mm,color=green!50!black,mark=triangle, mark size=2.5]
        plot coordinates {
(0.200,48243)
(0.300,40951)
(0.400,39325)
(0.500,38587)
        };
    \end{axis}
\end{tikzpicture}%
}}%
\end{small}
\vspace{-4mm}
\caption{Runtime vs.\ approximation error $\varepsilon$ ($k{=}100$, $|S|{=}10$).}
\label{fig:varying_eps_runtime}
\end{figure}
\section{Additional Related Work}\label{sec:related_work}
\textbf{Influence maximization (IMAX).} IMAX seeks a seed set of a given size that maximizes expected spread. \citet{kempe2003maximizing} first formulate IMAX as a combinatorial optimization problem under the independent cascade (IC) and linear threshold (LT) models, prove its NP-hardness, and present a greedy
algorithm that returns a $(\greedyFactor)$-approximate solution, where the marginal gain of each candidate node is estimated by Monte-Carlo simulations~\cite{metropolis1949monte}. 
A large volume of work~\cite{bharathi2007competitive,
leskovec2007cost, chen2009efficient, chen2010scalable,
chen2010scalableLT, goyal2011celf++, jung2012irie, goyal2011simpath,
ohsaka2014fast} explores more efficient algorithms, including heuristics without approximation guarantees. To improve scalability while retaining guarantees,
\citet{borgs2014maximizing} propose the \emph{reverse influence sampling} (RIS) technique, which converts IMAX into a maximum coverage problem over reverse reachable sets and achieves a time complexity that is nearly linear to the graph size. Later RIS-based algorithms~\cite{tang2014influence,tang2015influence,tang2018online,guo2022influence,nguyen2016stop,huang2017revisiting} further reduce costs through more efficient sampling procedures while preserving the approximation guarantees.

\spara{Influence minimization (IMIN)} IMIN is an important counterpart to IMAX, with applications such as misinformation containment~\cite{allcott2017social}. Existing approaches to minimize the influence spread generally fall into three categories, namely positive information spreading, edge blocking and node blocking. \citet{budak2011limiting} study positive information spreading under a competitive IC model and establish monotonicity and submodularity of the objective. Subsequent work develops sampling-based algorithms with approximation guarantees~\cite{tong2019beyond} and investigates time-sensitive settings~\cite{misinfo2022simpson}. The second line removes edges instead of introducing competing cascades, and has been examined under the LT and IC models by~\citet{kimura2008minimizing} and~\citet{khalil2014scalable}, respectively. For node blocking under the LT model, \citet{sun2023scalable} address node and edge blocking via submodular maximization with a partition matroid constraint. Under the IC model, \citet{wang2013negative} initiate the study, and \citet{xie2023minimizing} propose a dominator-tree-based estimation approach. More recent studies~\cite{sandimin2024VLDB,wang2025time} adopt the sandwich framework and report data-dependent approximation guarantees.
\section{Conclusion}\label{sec:conclusion}
In this paper, we study the important non-submodular influence minimization problem. We introduce reverse flow sketches to efficiently and unbiasedly estimate the objective function and its submodular bounding functions. Subsequently, we propose two scalable algorithms \ourg and \ours by instantiating the greedy and sandwich framework with the RF-sketch-based estimators, and provide a corrected analysis on the approximation guarantee of previous sandwich-based methods. Our experimental results on $10$ datasets demonstrate that the proposed methods are more efficient than existing algorithms on large-scale graphs.

\begin{acks}
When this work drew to a close, I still had not found a job. It was my girlfriend's unwavering support that carried me through those uncertain days and gave me the rare peace to keep doing research. To her, I dedicate this paper.
\end{acks}

\bibliographystyle{ACM-Reference-Format}
\balance
\bibliography{refs}

\appendix

\section{Limitation and Scope}
Our study focuses on proactive blocking, where the blocker set $B$ is chosen before propagation begins, aligned with prior work~\cite{sandimin2024VLDB,wang2025time,xie2023minimizing,wang2013negative}. In practice, this setting more commonly involves high-influence rumor sets $S$, where mitigating large-scale outbreaks carries greater impact. From a purely algorithmic perspective, however, forward sampling can outperform reverse sampling when the influence of $S$ is negligible. Specifically, comparing \ours with the forward method \cbfm, each forward simulation from $S$ incurs an expected cost of $O(\Psi(S))$, where $\Psi(S)$ denotes the expected number of out-edges examined. In contrast, generating one valid RF sketch incurs an expected cost of $O\left(\frac{m_s}{\sigma(S)}\expect{\sigma(v^\ast)}\right)$, where $v^\ast$ is sampled from $V_s$ proportionally to in-degree. When $\sigma(S)$ is negligible, $\Psi(S)$ is small while the valid-sample probability is very low, making forward sampling cheaper. Conversely, once $\sigma(S)$ and $\Psi(S)$ are non-negligible, RF-based methods become substantially more efficient. Note also that in extremely weak cases where $S$ has fewer than $k$ out-neighbors, the problem becomes trivial since any method can directly return those out-neighbors. We leave a theoretical comparison between reverse and forward greedy methods (\ie \ourg vs.\ \ag/\gr) to future work, following the analysis of prior studies (\eg \subsim~\cite{guo2022influence}) on influence estimation.

\section{Implementation Details}\label{app:algs}
Here we provide implementation details of \ourg and \ours.
\subsection{\ourg}
The pseudocode of \ourg is given in \Cref{alg:ourg}. We keep generating samples until $H$ valid RF sketches are obtained, and initialize the RD set of each valid sketch $R$ by running the Lengauer--Tarjan algorithm on $R$. Let $\mathcal{D}$ denote the collection of RD sets over all retained sketches. For blocker selection, \ourg follows the same two-stage scheme as \gr, but replaces the marginal gain $\widehat{D}(v\mid B)$ with the coverage $\Lambda_{\mathcal{D}}(v)$. Initially, the candidates are the out-neighbors of the seeds. In the greedy stage (Lines 3--7), \ourg iteratively selects the candidate with the largest coverage. Each selected node is deleted from every sketch containing it, after which the affected RD sets are recomputed with the Lengauer--Tarjan algorithm and the coverage counts are updated. In the replacement stage (Lines 7--14), \ourg revisits the selected nodes in reverse order. For each $b_i$, it restores the sketches and re-applies the blocking operations of the remaining nodes in $B_{-i}$, so that the resulting coverage reflects the marginal contribution of each candidate given $B_{-i}$. If some candidate attains a strictly larger coverage than $b_i$, it replaces $b_i$ in the solution. The procedure terminates once no replacement happens.

\begin{algorithm}[t]
\caption{\ourg}
\label{alg:ourg}
\algrenewcommand{\algorithmicrequire}{\textbf{Input:}}
\algrenewcommand{\algorithmicensure}{\textbf{Output:}}
\begin{small}
    \begin{algorithmic}[1]
    \Require The graph $G$, the unified rumor seed $s$, the blocker budget $k$, and the valid-sketch budget $H$.
    \Ensure The blocker set $B$.
    \State Keep sampling RF sketches until $H$ valid samples are obtained;
    \State $\rrsets \gets$ the valid RF sketches; $B\gets\emptyset$; $\mathcal{D} \gets \{\mathtt{RD} (R): R \in \rrsets\}$;

    \For{$i=1,\ldots,\min \{k, \abs{N_{\mathrm{out}}(s)}\}$}
        \State $b_i\gets\arg\max_{v\in N_{\mathrm{out}}(s) \setminus B}\Lambda_{\mathcal{D}}(v)$;
        \State $B\gets B\cup\{b_i\}$;
        \State $\mathcal{D} \gets$ \Call{BlockAndUpdate}{$\rrsets,b_i$};
    \EndFor

        \For{$i=\min \{k, \abs{N_{\mathrm{out}}(s)}\},\ldots,1$}
            \State $B_{-i}\gets B\setminus\{b_i\}$;
            \State $\mathcal{D} \gets$ \Call{ResetAndBlock}{$\rrsets,B_{-i}$};
            \State $v^\ast\gets
                \arg\max_{v\in V_s\setminus B_{-i}}\Lambda_{\mathcal{D}}(v)$;
            \If{$\Lambda_{\mathcal{D}}(v^\ast)>\Lambda_{\mathcal{D}}(b_i)$}
                \State $B\gets B_{-i}\cup\{v^\ast\}$;
                \State $\mathcal{D} \gets$ \Call{BlockAndUpdate}{$\rrsets,v^\ast$};
             \Else
                \State \textbf{break};
            \EndIf
        \EndFor
    \State \Return $B$;
\end{algorithmic}
\end{small}
\end{algorithm}

\begin{algorithm}[t]
\caption{\ours}
\label{alg:ours}
\algrenewcommand{\algorithmicrequire}{\textbf{Input:}}
\algrenewcommand{\algorithmicensure}{\textbf{Output:}}
\begin{small}
    \begin{algorithmic}[1]
    \Require The graph $G$, the seed set $S$, the budget $k$, and the error parameters $\varepsilon,\delta$.
    \Ensure The blocker set $B^\ast$.
    
    \State $\theta_{\max}\gets\text{Eq.~\eqref{eq:th_max}}$,  $\OPT_L\gets \max\limits_{B\subseteq N_{\mathrm{out}}(s),\,|B|\le k}\sum_{v\in B}p_{s,v}$
        \State $\theta_0\gets\theta_{\max}\cdot\frac{\varepsilon^2\OPT_L}{n}$,
        $i_{\max}\gets
        \left\lceil\log_2\frac{\theta_{\max}}{\theta}\right\rceil$;
    
    \State Generate two independent collections of random RF sketches
        $\rrsets$ and $\rrsets^\prime$ with
        $|\rrsets|=|\rrsets^\prime|=\theta_0$;
    \For{$i=1,\ldots,i_{\max}$}
        \State $\mathcal{I} \gets \{\mathtt{RI} (R): R \in \rrsets\}$, $\mathcal{D} \gets \{\mathtt{RD} (R): R \in \rrsets\}$
        \State $\mathcal{I}^\prime \gets \{\mathtt{RI} (R): R \in \rrsets^\prime \}$, $\mathcal{D}^\prime \gets \{\mathtt{RD} (R): R \in \rrsets^\prime\}$
        \State $B_L\gets $ \Call{MaxCover}{$\mathcal{D},k$},
            $B_U\gets$ \Call{MaxCover}{$\mathcal{I},k$};


        \State Compute $\nabla_L$ and $\nabla_U$ by Lemma~\ref{lem:emp_ratio} with
            $a=\ln\frac{3i_{\max}}{\delta}$;

        \If{$(\nabla_L\ge 1-1/\e-\varepsilon)
            \;\land\; (\nabla_U\ge 1-1/\e-\varepsilon)$}
            \State \textbf{break};
        \EndIf

        \State Double the sizes of $\rrsets$ and $\rrsets^\prime$
            by generating new RF sketches;
    \EndFor

    \If{$\abs{\rrsets} \geq \theta_{\rm max}$}
    Run line 5--7 once more to obtain $B_L$ and $B_U$;
    \EndIf
    \State $B_H \gets$ a heuristic solution for $D_s(\cdot)$;
    \State $\widehat{\sigma}_{G[V\setminus\cdot]}(S)
        \gets$ the $(\varepsilon,\delta)$-estimate of
        $\sigma_{G[V\setminus\cdot]}(S)$;

    \State $B^\ast\gets
        \arg\min_{B\in\{B_L,B_H,B_U\}}
        \widehat{\sigma}_{G[V\setminus B]}(S)$;
    \State \Return $B^\ast$;
\end{algorithmic}
\end{small}
\end{algorithm}

\subsection{\ours}
The pseudocode of \ours is given by \Cref{alg:ours}, which adapts the progressive sampling and validation framework of OPIM-C \cite{tang2018online} to RF sketches. It maintains two independent sketch collections, using $\rrsets$ to construct $B_L$ and $B_U$ through maximum coverage and $\rrsets^\prime$ to evaluate their empirical approximation ratios $\nabla_L$ and $\nabla_U$. The shared coverage structure allows us to reuse the concentration bounds underlying OPIM-C to derive $\theta_{\max}$ and the validation bounds. The sample sizes are doubled until both approximation bounds reach $1-1/\e-\varepsilon$ or the final round is reached. Finally, \ours returns the candidate among $B_L$, $B_U$, and the heuristic solution $B_H$ with the smallest estimated residual influence. The maximum sample size $\theta_{\max}$ and the empirical approximation bounds $\nabla_L$ and $\nabla_U$ are detailed as follows.

\spara{Computing $\theta_{\max}$}
Following existing work \cite{tang2018online,sandimin2024VLDB,wang2025time}, we have the following lemma.
\begin{lemma}[Adapted from Lemma 6.5 of \cbfm \cite{wang2025time}]\label{lem:theta_m}
    Define $\mathrm{OPT}_L^\prime=\max_{B\subseteq N_{\mathrm{out}}(s),\,|B|\le k}\sum_{v\in B}p_{s,v}$ and 
    \begin{small}
    \begin{equation}\label{eq:th_max}
    \theta_{\max}
=
\frac{
    2n_s
    \left(
        (1-1/\e)\sqrt{\ln\frac{6}{\delta}}
        +
        \sqrt{
            (1-1/\e)
            \left(
                \ln\binom{n_s}{k}
                + \ln\frac{6}{\delta}
            \right)
        }
    \right)^2
}{
    \varepsilon^2 \cdot \mathrm{OPT}_L^\prime
}.
\end{equation}
\end{small} 
 If the number of sample sets $\abs{\mathcal{D}}$ (resp. $\abs{\mathcal{I}}$) is larger than $\theta_{\max}$, the greedy algorithm on $\mathcal{D}$ (resp. $\mathcal{I}$) returns an $(1-1/\e-\varepsilon)$-approximate solution for $\underline{D_s}(\cdot)$ (resp. $\overline{D_s}(\cdot)$) with probability $1-\delta / 3$.
\end{lemma}
\begin{proof}[Proof Sketch]
    Following the analysis in \cbfm \cite{wang2025time}, we can derive the results by applying martingale inequalities on the RF-based estimators.
\end{proof}

\spara{Empirical approximation ratio} We introduce the following lemma to compute the empirical approximation ratios $\nabla_L$ and $\nabla_U$.
\begin{lemma}\label{lem:emp_ratio}
For any fixed $a$, by defining
$$
\nabla(\mathcal{X}, \mathcal{X}^\prime, B)
=
\frac{
    \left(
        \sqrt{\Lambda_{\mathcal{X}^\prime}(B)+2a/9}
        - \sqrt{a/2}
    \right)^2 - a/18
}{
    \left(
        \sqrt{\Lambda_{\mathcal{X}}(B)/(1-1/\e)+a/2}
        + \sqrt{a/2}
    \right)^2
},
$$
$$
\nabla_L
=
\nabla(\mathcal{D}, \mathcal{D}^\prime, B_L),
\qquad
\nabla_U
=
\nabla(\mathcal{I},\mathcal{I}^\prime,  B_U),
$$
we have
\begin{small}
    $$
\Pr\left[
    \frac{\underline{D_s}(B_L)}{\underline{D_s}(B_L^\circ)}
    \le \nabla_L
    \;\lor\;
    \frac{\overline{D_s}(B_U)}{\overline{D_s}(B_U^\circ)}
    \le \nabla_U
\right]
\le 4\exp(-a).
$$
\end{small}
\end{lemma}
\begin{proof}[Proof Sketch]
Let $\mathbb{D}(\cdot)$ denote either $\underline{D_s}(\cdot)$ or $\overline{D_s}(\cdot)$, and let $B$ be the corresponding blocker set. That is, $B=B_L$ when $\mathbb{D}(\cdot)=\underline{D_s}(\cdot)$, and $B=B_U$ when $\mathbb{D}(\cdot)=\overline{D_s}(\cdot)$. Similarly, let $\mathcal{X}$ be the unified notation for $\mathcal{D}$ and $\mathcal{I}$. 

To prove this lemma, it suffices to prove that
\begin{equation}\label{eq:emp_ratio}
\Pr\left[
    \frac{\mathbb{D}(B)}{\mathbb{D}(B^\circ)}
    \le \nabla(\mathcal{X},\mathcal{X}^\prime, B)
\right]
\le 2\exp(-a).
\end{equation}
Following OPIM-C \cite{tang2018online}, the upper bound of $\mathbb{D}(B^\circ)$ and the lower bound of $\mathbb{D}(B)$ are defined as follows.
\begin{small}
    \begin{align*}
\mathbb{D}^{u}(B^\circ)
&=
\left(
    \sqrt{
        \frac{\Lambda_{\mathcal{X}}(B)}
             {1-1/\e}
        +\frac{a}{2}
    }
    +\sqrt{\frac{a}{2}}
\right)^2
\cdot
\frac{n_s}{|\mathcal{X}|},
\\
\mathbb{D}^{l}(B)
&=
\left(
    \left(
        \sqrt{
            \Lambda_{\mathcal{X}^\prime}(B)
            +\frac{2a}{9}
        }
        -\sqrt{\frac{a}{2}}
    \right)^2
    -\frac{a}{18}
\right)
\cdot
\frac{n_s}{|\mathcal{X}^\prime|}.
\end{align*}
\end{small}

\noindent Thus, we have $\nabla(\mathcal{X}, \mathcal{X}^\prime, B) = \mathbb{D}^l(B) / \mathbb{D}^u(B^\circ)$.
Following the same analysis with existing martingale-based concentration bounds \cite{tang2015influence,tang2018online}, we are able to prove that $\Pr\left[
    \mathbb{D}(B)
    \le \mathbb{D}^l(B)
\right]
\le \exp(-a)$ and $\Pr \left[
    \mathbb{D}(B^\circ)
    \ge \mathbb{D}^u(B^\circ)
\right]
\le \exp(-a)$.

A union bound therefore proves Eq. (\ref{eq:emp_ratio}).
Applying another union bound over the two bounding objectives proves the lemma.
\end{proof}
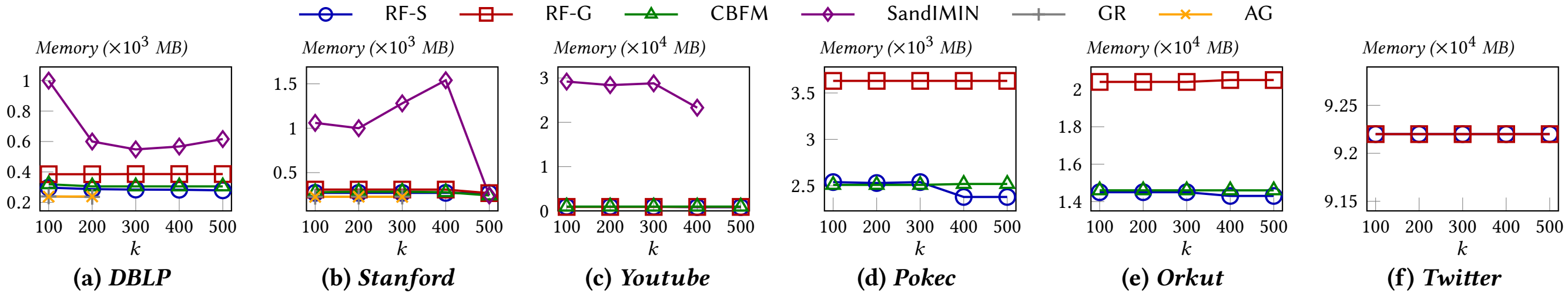
\begin{figure*}[!t]
\centering
\begin{small}

\pgfplotsset{
  ksweepbase/.style={
    width=0.21\linewidth,
    height=0.18\linewidth,
    xmin=80, xmax=520,
    xtick={100,200,300,400,500},
    scaled y ticks=false,
    every axis y label/.style={at={(current axis.north west)},right=8mm,above=0mm},
    every axis x label/.style={at={(current axis.south)},right=0mm,above=-6mm},
    label style={font=\scriptsize},
    tick label style={font=\scriptsize},
    tick pos=left,
  },
  ksweeptime/.style={
    ksweepbase,
  },
}

\begin{tikzpicture}
\begin{axis}[
  hide axis,
  scale only axis,
  width=0.88\textwidth,
  height=0.45cm,
  xmin=0, xmax=1,
  ymin=0, ymax=1,
  legend columns=6,
  legend style={
    draw=none,
    fill=none,
    font=\footnotesize,
    at={(0.5,0.5)},
    anchor=center,
    column sep=1.0em,
  },
]
\addlegendimage{line width=0.25mm,color=blue!70!black,mark=o, mark size=2pt}
\addlegendentry{\ours}
\addlegendimage{line width=0.25mm,color=red!70!black,mark=square, mark size=2pt}
\addlegendentry{\ourg}
\addlegendimage{line width=0.25mm,color=green!50!black,mark=triangle, mark size=2pt}
\addlegendentry{\cbfm}
\addlegendimage{line width=0.25mm,color=violet,mark=diamond, mark size=2pt}
\addlegendentry{\sandimin}
\addlegendimage{line width=0.25mm,color=gray,mark={+}, mark size=2pt}
\addlegendentry{\gr}
\addlegendimage{line width=0.25mm,color=orange,mark={x}, mark size=2pt}
\addlegendentry{\ag}
\end{axis}
\end{tikzpicture}
\par\vspace{-\lineskip}
\vspace{-1mm}
\noindent
\subfloat[{\em DBLP}]{{
\begin{tikzpicture}[scale=1]
    \begin{axis}[ksweepbase, xlabel={\em $k$}, ylabel={\em Memory ($\times 10^{3}$ MB)}, ymin=0.144, ymax=1.09]
    \addplot[line width=0.25mm,color=blue!70!black,mark=o, mark size=2.5]
        plot coordinates {
(100,0.297)
(200,0.287)
(300,0.284)
(400,0.283)
(500,0.279)
        };
    \addplot[line width=0.25mm,color=red!70!black,mark=square, mark size=2.5]
        plot coordinates {
(100,0.385)
(200,0.385)
(300,0.386)
(400,0.386)
(500,0.386)
        };
    \addplot[line width=0.25mm,color=green!50!black,mark=triangle, mark size=2.5]
        plot coordinates {
(100,0.319)
(200,0.305)
(300,0.305)
(400,0.305)
(500,0.305)
        };
    \addplot[line width=0.25mm,color=violet,mark=diamond, mark size=2.5]
        plot coordinates {
(100,1.00)
(200,0.600)
(300,0.548)
(400,0.567)
(500,0.616)
        };
    \addplot[line width=0.25mm,color=gray,mark={+}, mark size=2.5]
        plot coordinates {
(100,0.239)
(200,0.236)
        };
    \addplot[line width=0.25mm,color=orange,mark={x}, mark size=2.5]
        plot coordinates {
(100,0.238)
(200,0.239)
        };
    \end{axis}
\end{tikzpicture}%
}}%
\hfill
\subfloat[{\em Stanford}]{{
\begin{tikzpicture}[scale=1]
    \begin{axis}[ksweepbase, xlabel={\em $k$}, ylabel={\em Memory ($\times 10^{3}$ MB)}, ymin=0.069, ymax=1.69]
    \addplot[line width=0.25mm,color=blue!70!black,mark=o, mark size=2.5]
        plot coordinates {
(100,0.272)
(200,0.272)
(300,0.272)
(400,0.272)
(500,0.269)
        };
    \addplot[line width=0.25mm,color=red!70!black,mark=square, mark size=2.5]
        plot coordinates {
(100,0.309)
(200,0.309)
(300,0.309)
(400,0.309)
(500,0.269)
        };
    \addplot[line width=0.25mm,color=green!50!black,mark=triangle, mark size=2.5]
        plot coordinates {
(100,0.279)
(200,0.285)
(300,0.285)
(400,0.279)
(500,0.243)
        };
    \addplot[line width=0.25mm,color=violet,mark=diamond, mark size=2.5]
        plot coordinates {
(100,1.06)
(200,1.00)
(300,1.28)
(400,1.54)
(500,0.243)
        };
    \addplot[line width=0.25mm,color=gray,mark={+}, mark size=2.5]
        plot coordinates {
(100,0.227)
(200,0.229)
(300,0.229)
        };
    \addplot[line width=0.25mm,color=orange,mark={x}, mark size=2.5]
        plot coordinates {
(100,0.227)
(200,0.229)
(300,0.227)
        };
    \end{axis}
\end{tikzpicture}%
}}%
\hfill
\subfloat[{\em Youtube}]{{
\begin{tikzpicture}[scale=1]
    \begin{axis}[ksweepbase, xlabel={\em $k$}, ylabel={\em Memory ($\times 10^{4}$ MB)}, ymin=0, ymax=3.25]
    \addplot[line width=0.25mm,color=blue!70!black,mark=o, mark size=2.5]
        plot coordinates {
(100,0.095)
(200,0.094)
(300,0.095)
(400,0.085)
(500,0.085)
        };
    \addplot[line width=0.25mm,color=red!70!black,mark=square, mark size=2.5]
        plot coordinates {
(100,0.090)
(200,0.090)
(300,0.090)
(400,0.090)
(500,0.090)
        };
    \addplot[line width=0.25mm,color=green!50!black,mark=triangle, mark size=2.5]
        plot coordinates {
(100,0.097)
(200,0.097)
(300,0.097)
(400,0.097)
(500,0.097)
        };
    \addplot[line width=0.25mm,color=violet,mark=diamond, mark size=2.5]
        plot coordinates {
(100,2.92)
(200,2.84)
(300,2.88)
(400,2.33)
        };
    \end{axis}
\end{tikzpicture}%
}}%
\hfill
\subfloat[{\em Pokec}]{{
\begin{tikzpicture}[scale=1]
    \begin{axis}[ksweepbase, xlabel={\em $k$}, ylabel={\em Memory ($\times 10^{3}$ MB)}, ymin=2.23, ymax=3.78]
    \addplot[line width=0.25mm,color=blue!70!black,mark=o, mark size=2.5]
        plot coordinates {
(100,2.54)
(200,2.53)
(300,2.54)
(400,2.38)
(500,2.38)
        };
    \addplot[line width=0.25mm,color=red!70!black,mark=square, mark size=2.5]
        plot coordinates {
(100,3.63)
(200,3.63)
(300,3.63)
(400,3.63)
(500,3.63)
        };
    \addplot[line width=0.25mm,color=green!50!black,mark=triangle, mark size=2.5]
        plot coordinates {
(100,2.51)
(200,2.51)
(300,2.51)
(400,2.52)
(500,2.52)
        };
    \end{axis}
\end{tikzpicture}%
}}%
\hfill
\subfloat[{\em Orkut}]{{
\begin{tikzpicture}[scale=1]
    \begin{axis}[ksweepbase, xlabel={\em $k$}, ylabel={\em Memory ($\times 10^{4}$ MB)}, ymin=1.35, ymax=2.12]
    \addplot[line width=0.25mm,color=blue!70!black,mark=o, mark size=2.5]
        plot coordinates {
(100,1.45)
(200,1.45)
(300,1.45)
(400,1.43)
(500,1.43)
        };
    \addplot[line width=0.25mm,color=red!70!black,mark=square, mark size=2.5]
        plot coordinates {
(100,2.04)
(200,2.04)
(300,2.04)
(400,2.05)
(500,2.05)
        };
    \addplot[line width=0.25mm,color=green!50!black,mark=triangle, mark size=2.5]
        plot coordinates {
(100,1.46)
(200,1.46)
(300,1.46)
(400,1.46)
(500,1.46)
        };
    \end{axis}
\end{tikzpicture}%
}}%
\hfill
\subfloat[{\em Twitter}]{{
\begin{tikzpicture}[scale=1]
    \begin{axis}[ksweepbase, xlabel={\em $k$}, ylabel={\em Memory ($\times 10^{4}$ MB)}, ymin=9.14, ymax=9.29]
    \addplot[line width=0.25mm,color=blue!70!black,mark=o, mark size=2.5]
        plot coordinates {
(100,9.22)
(200,9.22)
(300,9.22)
(400,9.22)
(500,9.22)
        };
    \addplot[line width=0.25mm,color=red!70!black,mark=square, mark size=2.5]
        plot coordinates {
(100,9.22)
(200,9.22)
(300,9.22)
(400,9.22)
(500,9.22)
        };
    \end{axis}
\end{tikzpicture}%
}}%
\end{small}
\vspace{-4mm}
\caption{Peak memory vs.\ blocking budget $k$ ($|S|{=}10$).}
\label{fig:varying_k_memory}
\end{figure*}
\begin{figure*}[!t]
\centering
\begin{small}

\pgfplotsset{
  ssweepbase/.style={
    width=0.21\linewidth,
    height=0.18\linewidth,
    xmin=5, xmax=55,
    xtick={10,20,30,40,50},
    scaled y ticks=false,
    every axis y label/.style={at={(current axis.north west)},right=8mm,above=0mm},
    every axis x label/.style={at={(current axis.south)},right=0mm,above=-6mm},
    label style={font=\scriptsize},
    tick label style={font=\scriptsize},
    tick pos=left,
  },
  ssweeptime/.style={
    ssweepbase,
  },
}

\noindent
\subfloat[{\em DBLP}]{{
\begin{tikzpicture}[scale=1]
    \begin{axis}[ssweepbase, xlabel={\em $|S|$}, ylabel={\em Memory ($\times 10^{3}$ MB)}, ymin=0, ymax=8.67]
    \addplot[line width=0.25mm,color=blue!70!black,mark=o, mark size=2.5]
        plot coordinates {
(10,0.297)
(20,0.258)
(30,0.258)
(40,0.258)
(50,0.258)
        };
    \addplot[line width=0.25mm,color=red!70!black,mark=square, mark size=2.5]
        plot coordinates {
(10,0.385)
(20,0.400)
(30,0.402)
(40,0.402)
(50,0.403)
        };
    \addplot[line width=0.25mm,color=green!50!black,mark=triangle, mark size=2.5]
        plot coordinates {
(10,0.319)
(20,0.324)
(30,0.319)
(40,0.323)
(50,0.324)
        };
    \addplot[line width=0.25mm,color=violet,mark=diamond, mark size=2.5]
        plot coordinates {
(10,1.00)
(20,1.66)
(30,2.17)
(40,2.97)
(50,7.76)
        };
    \addplot[line width=0.25mm,color=gray,mark={+}, mark size=2.5]
        plot coordinates {
(10,0.239)
(20,0.239)
(30,0.241)
(40,0.235)
(50,0.233)
        };
    \addplot[line width=0.25mm,color=orange,mark={x}, mark size=2.5]
        plot coordinates {
(10,0.238)
(20,0.239)
(30,0.238)
(40,0.234)
(50,0.234)
        };
    \end{axis}
\end{tikzpicture}%
}}%
\hfill
\subfloat[{\em Stanford}]{{
\begin{tikzpicture}[scale=1]
    \begin{axis}[ssweepbase, xlabel={\em $|S|$}, ylabel={\em Memory ($\times 10^{3}$ MB)}, ymin=0, ymax=5.12]
    \addplot[line width=0.25mm,color=blue!70!black,mark=o, mark size=2.5]
        plot coordinates {
(10,0.272)
(20,0.249)
(30,0.249)
(40,0.249)
(50,0.249)
        };
    \addplot[line width=0.25mm,color=red!70!black,mark=square, mark size=2.5]
        plot coordinates {
(10,0.309)
(20,0.306)
(30,0.301)
(40,0.296)
(50,0.301)
        };
    \addplot[line width=0.25mm,color=green!50!black,mark=triangle, mark size=2.5]
        plot coordinates {
(10,0.279)
(20,0.279)
(30,0.283)
(40,0.282)
(50,0.282)
        };
    \addplot[line width=0.25mm,color=violet,mark=diamond, mark size=2.5]
        plot coordinates {
(10,1.06)
(20,2.11)
(30,2.87)
(40,3.58)
(50,4.60)
        };
    \addplot[line width=0.25mm,color=gray,mark={+}, mark size=2.5]
        plot coordinates {
(10,0.227)
(20,0.223)
(30,0.230)
(40,0.229)
(50,0.232)
        };
    \addplot[line width=0.25mm,color=orange,mark={x}, mark size=2.5]
        plot coordinates {
(10,0.227)
(20,0.228)
(30,0.228)
(40,0.230)
(50,0.234)
        };
    \end{axis}
\end{tikzpicture}%
}}%
\hfill
\subfloat[{\em Youtube}]{{
\begin{tikzpicture}[scale=1]
    \begin{axis}[ssweepbase, xlabel={\em $|S|$}, ylabel={\em Memory ($\times 10^{5}$ MB)}, ymin=0, ymax=1.79]
    \addplot[line width=0.25mm,color=blue!70!black,mark=o, mark size=2.5]
        plot coordinates {
(10,0.009)
(20,0.009)
(30,0.009)
(40,0.009)
(50,0.009)
        };
    \addplot[line width=0.25mm,color=red!70!black,mark=square, mark size=2.5]
        plot coordinates {
(10,0.009)
(20,0.009)
(30,0.009)
(40,0.009)
(50,0.009)
        };
    \addplot[line width=0.25mm,color=green!50!black,mark=triangle, mark size=2.5]
        plot coordinates {
(10,0.010)
(20,0.010)
(30,0.010)
(40,0.010)
(50,0.010)
        };
    \addplot[line width=0.25mm,color=violet,mark=diamond, mark size=2.5]
        plot coordinates {
(10,0.292)
(20,0.718)
(30,0.985)
(40,1.31)
(50,1.60)
        };
    \end{axis}
\end{tikzpicture}%
}}%
\hfill
\subfloat[{\em Pokec}]{{
\begin{tikzpicture}[scale=1]
    \begin{axis}[ssweepbase, xlabel={\em $|S|$}, ylabel={\em Memory ($\times 10^{5}$ MB)}, ymin=0, ymax=1.78]
    \addplot[line width=0.25mm,color=blue!70!black,mark=o, mark size=2.5]
        plot coordinates {
(10,0.025)
(20,0.024)
(30,0.024)
(40,0.024)
(50,0.024)
        };
    \addplot[line width=0.25mm,color=red!70!black,mark=square, mark size=2.5]
        plot coordinates {
(10,0.036)
(20,0.035)
(30,0.034)
(40,0.033)
(50,0.032)
        };
    \addplot[line width=0.25mm,color=green!50!black,mark=triangle, mark size=2.5]
        plot coordinates {
(10,0.025)
(20,0.025)
(30,0.025)
(40,0.025)
(50,0.025)
        };
    \addplot[line width=0.25mm,color=violet,mark=diamond, mark size=2.5]
        plot coordinates {
(50,1.59)
        };
    \end{axis}
\end{tikzpicture}%
}}%
\hfill
\subfloat[{\em Orkut}]{{
\begin{tikzpicture}[scale=1]
    \begin{axis}[ssweepbase, xlabel={\em $|S|$}, ylabel={\em Memory ($\times 10^{4}$ MB)}, ymin=1.35, ymax=2.12]
    \addplot[line width=0.25mm,color=blue!70!black,mark=o, mark size=2.5]
        plot coordinates {
(10,1.45)
(20,1.43)
(30,1.43)
(40,1.43)
(50,1.43)
        };
    \addplot[line width=0.25mm,color=red!70!black,mark=square, mark size=2.5]
        plot coordinates {
(10,2.04)
(20,1.75)
(30,1.62)
(40,1.52)
(50,1.46)
        };
    \addplot[line width=0.25mm,color=green!50!black,mark=triangle, mark size=2.5]
        plot coordinates {
(10,1.46)
(20,1.46)
(30,1.46)
(40,1.46)
(50,1.46)
        };
    \end{axis}
\end{tikzpicture}%
}}%
\hfill
\subfloat[{\em Twitter}]{{
\begin{tikzpicture}[scale=1]
    \begin{axis}[ssweepbase, xlabel={\em $|S|$}, ylabel={\em Memory ($\times 10^{4}$ MB)}, ymin=9.15, ymax=9.30]
    \addplot[line width=0.25mm,color=blue!70!black,mark=o, mark size=2.5]
        plot coordinates {
(10,9.22)
(20,9.22)
(30,9.22)
(40,9.23)
(50,9.22)
        };
    \addplot[line width=0.25mm,color=red!70!black,mark=square, mark size=2.5]
        plot coordinates {
(10,9.22)
(20,9.22)
(30,9.22)
(40,9.22)
(50,9.22)
        };
    \end{axis}
\end{tikzpicture}%
}}%
\end{small}
\vspace{-4mm}
\caption{Peak memory vs.\ rumor-set size $|S|$ ($k{=}100$).}
\label{fig:varying_s_memory}
\end{figure*}
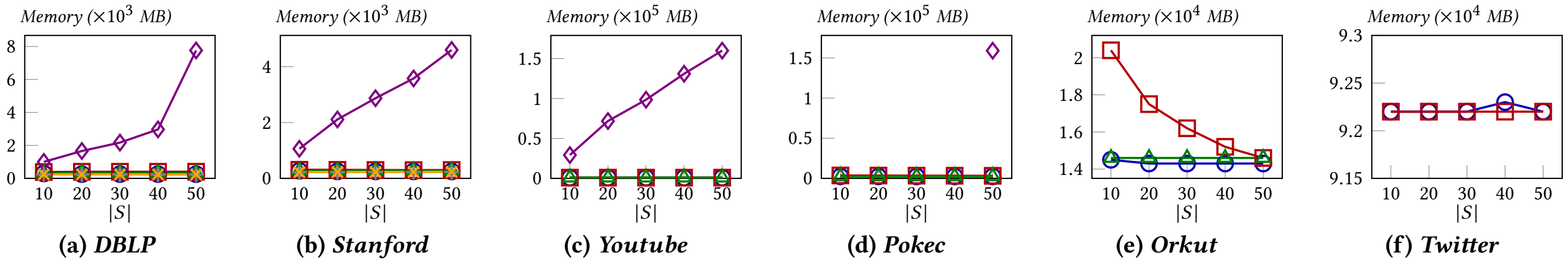
\vspace{-2mm}
\section{Missing Proofs}\label{app:proof}
\begin{proof}[Proof Sketch of \Cref{lem:samp_time}]
    Sampling an RF sketch is analogous to RR-set sampling, requiring only one additional forward pass over each valid sketch without increasing the asymptotic cost. Hence, its time complexity follows directly from \citet{tang2014influence}.
\end{proof}
\begin{proof}[Proof of Lemma~\ref{lem:est_ori}]
Fix a live-edge sample $\phi$ and let $\Gamma_\phi(s)$ be the nodes reachable from~$s$ under~$\phi$.
For $u\in \Gamma_\phi(s)$, let $R_u$ be the reverse flow sketch with root~$u$ under~$\phi$. Then $s\in V_{R_u}$ iff $u\in \Gamma_\phi(s)$, and $B\oslash R_u$ holds iff deleting~$B$ blocks every path from $s$ to $u$ in~$\phi$. Thus, $u\in \Gamma_\phi(s)$ is no longer influenced after blocking~$B$ iff $(s\in V_{R_u})\wedge(B\oslash R_u)$, and by definition we have
\begin{small}
    \[
D_s(B)=\mathbb{E}_\phi\Bigl[\sum_{u\in \Gamma_\phi(s)}\mathbb{I}\bigl[(s\in V_{R_u})\wedge(B\oslash R_u)\bigr]\Bigr].
\]
\end{small}

If a random RF sketch $R$ draws $\phi$ and then a root $u$ uniformly from~$V_s$, setting $R=R_u$, then $u\notin \Gamma_\phi(s)$ implies $(s\in V_R)\wedge(B\oslash R)$ is false, and
\begin{small}
    \[
\Pr\bigl[(s\in V_R)\wedge(B\oslash R)\mid\phi\bigr]
=\frac{1}{n_s}\sum_{u\in \Gamma_\phi(s)}\mathbb{I}\bigl[(s\in V_{R_u})\wedge(B\oslash R_u)\bigr].
\]
\end{small}

\noindent Taking expectation over~$\phi$ proves the lemma.
\end{proof}

\begin{proof}[Proof of Lemma~\ref{lem:estlb}]
Fix $\phi$ and let $\Gamma_\phi(s)\subseteq V_s$ be the nodes reachable from~$s$ under~$\phi$.
For $u\in \Gamma_\phi(s)$, let $R_u$ be the reverse flow sketch with root~$u$ under~$\phi$, and write $\mathtt{RD}(R_u)$ for its RD set.

We first relate the lower-bounding union to RD intersections.
By definition, $w\in N_\phi(v)$ iff blocking $v$ alone prevents the activation of~$w$ in~$\phi$.
Equivalently, every $s\!\leadsto\! w$ path in~$\phi$ passes through~$v$.
For $u\in \Gamma_\phi(s)$, this holds for $w=u$ if and only if $v\in \mathtt{RD}(R_u)$,
because $\mathtt{RD}(R_u)$ consists of the root~$u$ and all nodes that dominate~$u$ with respect to~$s$ on~$R_u$.
Therefore,
\begin{small}
    \[
u\in \bigcup_{v\in B} N_\phi(v)
\quad\Longleftrightarrow\quad
B\cap \mathtt{RD}(R_u)\neq\emptyset.
\]
\end{small}

\noindent Nodes not in $\Gamma_\phi(s)$ cannot be activated by~$s$ under~$\phi$ and do not contribute to the union, so
\begin{small}
    \[
\Bigl|\bigcup_{v\in B} N_\phi(v)\Bigr|
=\sum_{u\in \Gamma_\phi(s)}\mathbb{I}\bigl[B\cap \mathtt{RD}(R_u)\neq\emptyset\bigr].
\]
\end{small}

\noindent Taking expectation over $\phi\sim G$ gives
\begin{small}
    \[
\underline{D_s}(B)
=\mathbb{E}_\phi\Bigl[\sum_{u\in \Gamma_\phi(s)}\mathbb{I}\bigl[B\cap \mathtt{RD}(R_u)\neq\emptyset\bigr]\Bigr].
\]
\end{small}

Now let $R$ be a random RF sketch obtained by drawing $\phi$ and then a root $u$ uniformly from~$V_s$, and setting $R=R_u$.
If $u\notin \Gamma_\phi(s)$ then $\mathtt{RD}(R_u)$ does not yield a prevention event and $B\cap \mathtt{RD}(R)=\emptyset$.
Hence, for each fixed~$\phi$,
\begin{small}
    \[
\Pr\bigl[B\cap \mathtt{RD}(R)\neq\emptyset\mid\phi\bigr]
=\frac{1}{n_s}\sum_{u\in \Gamma_\phi(s)}\mathbb{I}\bigl[B\cap \mathtt{RD}(R_u)\neq\emptyset\bigr].
\]
\end{small}
Multiplying by $n_s$ and taking expectation over~$\phi$ yields
$\underline{D_s}(B)=n_s\cdot\Pr\bigl[B\cap \mathtt{RD}(R)\neq\emptyset\bigr]$.
\end{proof}

\begin{proof}[Proof of Lemma~\ref{lem:RI_est}]
Fix $\phi$ and let $\phi_s$ be the subgraph of~$\phi$ induced by $\Gamma_\phi(s)\setminus S$.
For $u\in \Gamma_\phi(s)\setminus S$, let $R_u$ be the reverse flow sketch with root~$u$ under~$\phi$. For each $u\in \Gamma_\phi(s)\setminus S$,
\begin{equation}\label{eq:ri-hit}
u \text{ is reachable from $B$ in $\phi_s$}
\quad\Longleftrightarrow\quad
B\cap \mathtt{RI}(R_u)\neq\emptyset.
\end{equation}
If $B\cap \mathtt{RI}(R_u)\neq\emptyset$, pick $v\in B\cap \mathtt{RI}(R_u)$.
Then $v\in V_{R_u}$ and $v\neq s$, so $v$ lies on an $s\!\leadsto\! u$ path in~$\phi$ and hence $v\in \Gamma_\phi(s)\setminus S$.
By the optimistic upper-bound semantics (each blocker protects every non-seed node reachable from both the blocker and~$s$), $v$ can reach $u$ in~$\phi_s$, so $u$ is reachable from~$B$ in~$\phi_s$.
Conversely, if $u$ is reachable from $B$ in~$\phi_s$, then there exists $v\in B\cap \Gamma_\phi(s)\setminus S$ with a $v\!\leadsto\! u$ path in~$\phi_s$, hence in~$\phi$.
Since $u\in \Gamma_\phi(s)$, this path extends to an $s\!\leadsto\! u$ path that contains~$v$, so $v\in V_{R_u}\setminus\{s\}=\mathtt{RI}(R_u)$ and $B\cap \mathtt{RI}(R_u)\neq\emptyset$.

Because $\phi_s$ is induced by $\Gamma_\phi(s)\setminus S$, every node counted by $I_{\phi_s}(B)$ lies in $\Gamma_\phi(s)\setminus S$, and each such node is counted exactly once.
Thus
\begin{small}
    \[
I_{\phi_s}(B)=\sum_{u\in \Gamma_\phi(s)\setminus S}\mathbb{I}\bigl[B\cap \mathtt{RI}(R_u)\neq\emptyset\bigr],
\]
\end{small}
and
\begin{small}
    \[
\overline{D_s}(B)
=\mathbb{E}_\phi\Bigl[\sum_{u\in \Gamma_\phi(s)\setminus S}\mathbb{I}\bigl[B\cap \mathtt{RI}(R_u)\neq\emptyset\bigr]\Bigr].
\]
\end{small}

Let $R$ be a random RF sketch obtained by drawing $\phi$ and a root $u$ uniformly from~$V_s$, and setting $R=R_u$.
If $u\notin \Gamma_\phi(s)\setminus S$, then $\mathtt{RI}(R_u)$ cannot witness reachability in~$\phi_s$ and $B\cap \mathtt{RI}(R)=\emptyset$.
Therefore,
\begin{small}
    \[
\Pr\bigl[B\cap \mathtt{RI}(R)\neq\emptyset\mid\phi\bigr]
=\frac{1}{n_s}\sum_{u\in \Gamma_\phi(s)\setminus S}\mathbb{I}\bigl[B\cap \mathtt{RI}(R_u)\neq\emptyset\bigr].
\]
\end{small}

\noindent Multiplying by $n_s$ and taking expectation over~$\phi$ yields
$\overline{D_s}(B)=n_s\cdot\Pr\bigl[B\cap \mathtt{RI}(R)\neq\emptyset\bigr]$.
\end{proof}

\begin{proof}[Proof of \Cref{thm:time_ourg}]
    The number of samples to reach $H$ valid samples is $\frac{n_s H}{\sigma(s)}$ in expectation. Each RF sketch takes $O(\frac{m_s}{n_s} \expect{\sigma(v^\ast)})$ time to generate. Hence, sampling takes $O(H m_s \frac{\expect{\sigma(v^\ast)}}{\sigma(s)})$ in expectation. For selection, we run the Lengauer–Tarjan algorithm for every valid sample. Then in each trial, we select the node with the highest coverage and update the RD set correspondingly, which takes $O(k H \expect{m_R \alpha(m_R, n_R)})$ in total. Since $\alpha(m, n)$ is non-increasing in $m$ and $\alpha(n) = \alpha(n, n)$ is non-decreasing in $n$, $m_R + n_R \ge n_R$ and $n_R \le n_s$ imply $\alpha(m_R + n_R, n_R) \le \alpha(n_R, n_R) \le \alpha(n_s, n_s) = \alpha(n_s)$. Define $\tau = \expect{m_R}$. Since each RF sketch is valid with probability $\frac{\sigma(s)}{n_s}$ and traverses $\frac{m_s}{n_s}\expect{\sigma(v^\ast)}$ edges in expectation, the law of total expectation yields $\tau \le \frac{\frac{m_s}{n_s}\expect{\sigma(v^\ast)}}{\sigma(s)/n_s} = \frac{\expect{\sigma(v^\ast)}}{\sigma(s)} m_s$. Together with $m_R \le m_s$, we have $\tau \le \min\left\{m_s, \frac{\expect{\sigma(v^\ast)}}{\sigma(s)} m_s\right\}$. The replacement stage proceeds for at most $k$ rounds and selecting the best node does not take more time than scanning the sketches. So the total expected time complexity is 
    $O\left(kH \tau \alpha(n_s) + H m_s\frac{\expect{\sigma(v^\ast)}}{\sigma(s)}\right).$
\end{proof}

\begin{proof}[Proof of \Cref{thm:time_bm}]
 According to OPIM-C's analysis \cite{tang2018online}, the expected number of samples is $O\left(\frac{(k\ln (n_s) + \ln(1/\delta)) n_s}{\varepsilon^2 \OPT}  \right)$, where $\OPT$ is the optimal solution of the optimization objective. Since we always have $\underline{D_s}(B_L^\circ) \leq \overline{D_s} (B^\circ_U)$, the expected number of samples is $O\left(\frac{(k\ln (n_s) + \ln(1/\delta)) n_s}{\varepsilon^2 \underline{D_s}(B_L^\circ)}  \right)$. Generating each random RF sketch takes $O(\frac{m_s}{n_s} \expect{\sigma(v^\ast)})$ time. For the generation of RD sets, it costs $O(m_R \alpha (m_R+n_R, n_R))$ time. So the sample set generation process takes $O(\frac{m_s}{n_s} \expect{\sigma(v^\ast)} \alpha(n_s))$ altogether.
 The \textsc{MaxCover} operation costs linear time and hence dominated by the sampling time.
\end{proof}
\begin{proof}[Proof of \Cref{thm:approx}]
Consider the event on which both candidates' approximation guarantees (failure probability $2\delta$) and all influence-estimation guarantees hold (failure probability $3\delta$). By the union bound,
this event has probability at least
$1-5\delta$.

According to the theoretical guarantee of the standard sandwich framework \cite{sandimin2024VLDB,competition2015},
we have
$$
\max\{D_s(B_L),D_s(B_H),D_s(B_U)\}
\ge \eta D_s(B^\circ).
$$
Because
$\psi_s(B)=\psi_s(\emptyset)-D_s(B)$, it follows that
$$
\min_{B\in\mathcal C}\psi_s(B)
\le \psi_s(\emptyset)-\eta D_s(B^\circ).
$$

Let $ B^\ast = \argmin_{B \in C} \widehat{\psi}_s(B)$. By the selection rule and the simultaneous estimation guarantees,
for every $B\in\mathcal C$, 
$$
(1-\gamma)\psi_s(B^\ast)
\le \widehat{\psi}_s(B^\ast)
\le \widehat{\psi}_s(B)
\le (1+\gamma)\psi_s(B).
$$
Consequently,
$$
\begin{aligned}
\psi_s(B^\ast)
&\le \frac{1+\gamma}{1-\gamma}
     \min_{B\in\mathcal C}\psi_s(B)\\
&\le \frac{1+\gamma}{1-\gamma}
     \bigl[\psi_s(\emptyset)-\eta D_s(B^\circ)\bigr]\\
&= \frac{1+\gamma}{1-\gamma}
   \left[1+(1-\eta)
   \frac{D_s(B^\circ)}{\psi_s(B^\circ)}\right]
   \psi_s(B^\circ),
\end{aligned}
$$
where the equality uses
$\psi_s(\emptyset)=\psi_s(B^\circ)+D_s(B^\circ)$.
\end{proof}

\section{Additional Evaluation}\label{app:exp}
\textbf{Memory usage.} Figs.~\ref{fig:varying_k_memory} and~\ref{fig:varying_s_memory} show that the peak memory of \ours and \ourg stays nearly flat as $k$ and~$|S|$ grow, whereas \sandimin's footprint increases sharply on medium and large graphs.
Relative to \sandimin over all reported $|S|$ settings, \ours and \ourg use $22.29\times$ and $19.64\times$ less memory on average (geometric mean), with the largest gap on Youtube at $|S|=50$ ($187.83\times$ and $185.45\times$, respectively).
Peak memory of \cbfm is comparable to ours, while \ourg incurs a modest overhead over \ours due to persistent RF sketches but remains far below \sandimin.

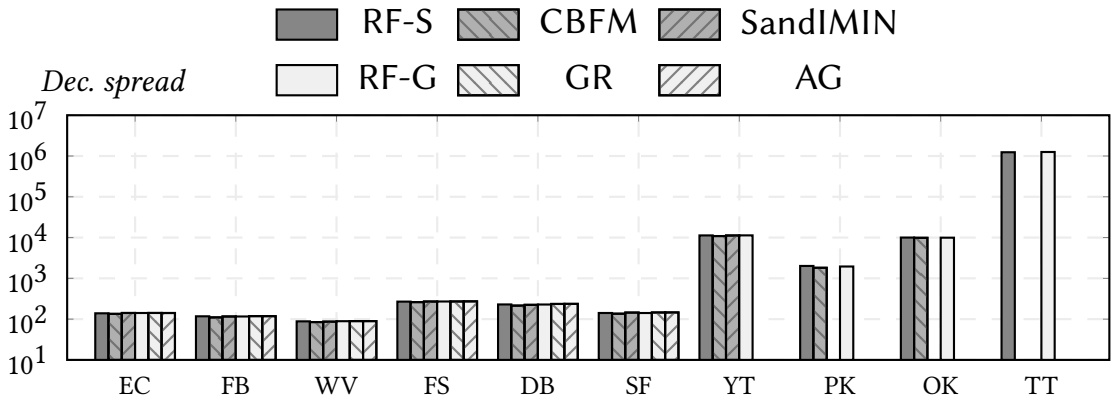
\begin{figure}[!t]
\centering
\begin{tikzpicture}
\begin{axis}[
    ybar,
    area legend/.style={
        legend image code/.code={
            \draw[#1] (0cm,-0.1cm) rectangle (0.4cm,0.1cm);
        }
    },
    bar width=2.5pt,
    width=\columnwidth,
    height=3.2cm,
    xmin=1,
    xmax=10,
    ymode=log,
    log basis y=10,
    log origin=infty,
    ymin=10,
    ymax=10000000,
    enlarge x limits=0.075,
    enlarge y limits=false,
    clip=true,
    tick align=inside,
    tickwidth=1pt,
    major tick length=1.2pt,
    xtick={1,2,3,4,5,6,7,8,9,10},
    xticklabels={EC,FB,WV,FS,DB,SF,YT,PK,OK,TT},
    x tick label style={font=\tiny},
    y tick label style={font=\tiny},
    ylabel={\em Dec. spread},
    every axis y label/.style={at={(current axis.north west)},right=3mm,above=0mm},
    label style={font=\scriptsize},
    ytick={10,100,1000,10000,100000,1000000,10000000},
    yticklabels={$10^{1}$,$10^{2}$,$10^{3}$,$10^{4}$,$10^{5}$,$10^{6}$,$10^{7}$},
    ytickmin=10,
    ytickmax=10000000,
    minor y tick num=0,
    log ticks with fixed point,
    invoke before ticks/.code={%
        \pgfkeys{/pgfplots/ytick={10,100,1000,10000,100000,1000000,10000000}}%
    },
    legend style={at={(0.5,1.02)},anchor=south,legend columns=3,font=\footnotesize,draw=none,fill=none,column sep=0.35em,row sep=0.12cm,nodes={inner sep=0.5pt}},
    grid=major,
    grid style={dashed,gray!15},
    every axis plot/.append style={draw=black},
]

\addplot[forget plot,fill=gray!95,bar shift=-6.25pt,draw=black]
    coordinates {(1,138.987) (2,117.338) (3,88.211) (4,268.738) (5,229.129) (6,141.423) (7,11289.82) (8,2013.380) (9,10005.611) (10,1237231)};
\addplot[forget plot,fill=gray!62,bar shift=-3.75pt,postaction={pattern=north west lines,pattern color=black!55}]
    coordinates {(1,134.647) (2,110.257) (3,84.614) (4,261.277) (5,214.480) (6,135.826) (7,10894.65) (8,1815.180) (9,9862.396) (10,nan)};
\addplot[forget plot,fill=gray!62,bar shift=-1.25pt,postaction={pattern=north east lines,pattern color=black!55}]
    coordinates {(1,141.544) (2,116.136) (3,86.753) (4,270.209) (5,224.030) (6,144.815) (7,11245.97) (8,nan) (9,nan) (10,nan)};
\addplot[forget plot,fill=gray!12,bar shift=1.25pt,draw=black]
    coordinates {(1,141.389) (2,116.109) (3,89.009) (4,270.714) (5,228.278) (6,141.236) (7,11322.17) (8,1952.391) (9,9936.453) (10,1255023)};
\addplot[forget plot,fill=gray!12,bar shift=3.75pt,postaction={pattern=north west lines,pattern color=black!50}]
    coordinates {(1,141.650) (2,118.406) (3,89.443) (4,271.108) (5,235.596) (6,145.515) (7,nan) (8,nan) (9,nan) (10,nan)};
\addplot[forget plot,fill=gray!12,bar shift=6.25pt,postaction={pattern=north east lines,pattern color=black!50}]
    coordinates {(1,141.318) (2,118.268) (3,89.418) (4,272.632) (5,236.632) (6,145.815) (7,nan) (8,nan) (9,nan) (10,nan)};
\addlegendimage{area legend,fill=gray!95,draw=black}
\addlegendentry{\ours}
\addlegendimage{area legend,fill=gray!62,postaction={pattern=north west lines,pattern color=black!55}}
\addlegendentry{\cbfm}
\addlegendimage{area legend,fill=gray!62,postaction={pattern=north east lines,pattern color=black!55}}
\addlegendentry{\sandimin}
\addlegendimage{area legend,fill=gray!12,draw=black}
\addlegendentry{\ourg}
\addlegendimage{area legend,fill=gray!12,postaction={pattern=north west lines,pattern color=black!50}}
\addlegendentry{\gr}
\addlegendimage{area legend,fill=gray!12,postaction={pattern=north east lines,pattern color=black!50}}
\addlegendentry{\ag}
\end{axis}
\end{tikzpicture}
\vspace{-4mm}
\caption{Dec. spread on ten datasets (out-degree rumor set, $|S|{=}10$, $k{=}100$).}
\label{fig:outdeg_seed_saved_bar}
\end{figure}

\spara{Exp-6: Vary seeding strategy} In this experiment, we select the rumor set as the $10$ nodes with the highest out-degree.
Figures ~\ref{fig:outdeg_seed_saved_bar} and ~\ref{fig:outdeg_seed_time_bar} report decreased spread and runtime under the default setting ($|S|{=}10$, $k{=}100$). The decreased spread stays aligned across methods. Across all tested datasets, \ours\ and \ourg\ remain the fastest sandwich- and greedy-based methods, respectively. \ours\ is faster than \cbfm\ by a speedup of $33.43\times$ on average, with the largest gap on Youtube ($998.06\times$). 

\begin{figure}[!t]
\centering
\begin{tikzpicture}
\begin{axis}[
    ybar,
    bar width=2.5pt,
    width=\columnwidth,
    height=3.2cm,
    xmin=1,
    xmax=10,
    ymode=log,
    log basis y=10,
    log origin=infty,
    ymin=0.1,
    ymax=100000,
    enlarge x limits=0.075,
    enlarge y limits=false,
    clip=true,
    tick align=inside,
    tickwidth=1pt,
    major tick length=1.2pt,
    xtick={1,2,3,4,5,6,7,8,9,10},
    xticklabels={EC,FB,WV,FS,DB,SF,YT,PK,OK,TT},
    x tick label style={font=\tiny},
    y tick label style={font=\tiny},
    ylabel={\em Running time (sec)},
    every axis y label/.style={at={(current axis.north west)},right=3mm,above=0mm},
    label style={font=\scriptsize},
    ytick={0.1,1,10,100,1000,10000,100000},
    yticklabels={$10^{-1}$,$10^{0}$,$10^{1}$,$10^{2}$,$10^{3}$,$10^{4}$,$10^{5}$},
    ytickmin=0.1,
    ytickmax=100000,
    minor y tick num=0,
    log ticks with fixed point,
    invoke before ticks/.code={%
        \pgfkeys{/pgfplots/ytick={0.1,1,10,100,1000,10000,100000}}%
    },
    grid=major,
    grid style={dashed,gray!15},
    every axis plot/.append style={draw=black},
]

\addplot[forget plot,fill=gray!95,bar shift=-6.25pt,draw=black]
    coordinates {(1,0.555) (2,3.115) (3,0.358) (4,1.371) (5,50.751) (6,2.697) (7,5.505) (8,136.970) (9,206.137) (10,37.714)};
\addplot[forget plot,fill=gray!62,bar shift=-3.75pt,postaction={pattern=north west lines,pattern color=black!55}]
    coordinates {(1,1.394) (2,28.795) (3,5.645) (4,8.826) (5,554.965) (6,655.251) (7,5494.344) (8,13166.49) (9,17885.87) (10,nan)};
\addplot[forget plot,fill=gray!62,bar shift=-1.25pt,postaction={pattern=north east lines,pattern color=black!55}]
    coordinates {(1,3.710) (2,58.284) (3,11.942) (4,37.584) (5,33363.003) (6,691.735) (7,20855.21) (8,nan) (9,nan) (10,nan)};
\addplot[forget plot,fill=gray!12,bar shift=1.25pt,draw=black]
    coordinates {(1,7.422) (2,3.261) (3,1.207) (4,13.535) (5,26.165) (6,7.088) (7,4.707) (8,46.587) (9,146.335) (10,120.913)};
\addplot[forget plot,fill=gray!12,bar shift=3.75pt,postaction={pattern=north west lines,pattern color=black!50}]
    coordinates {(1,107.168) (2,658.024) (3,514.758) (4,2351.275) (5,44092.68) (6,41236.69) (7,nan) (8,nan) (9,nan) (10,nan)};
\addplot[forget plot,fill=gray!12,bar shift=6.25pt,postaction={pattern=north east lines,pattern color=black!50}]
    coordinates {(1,103.579) (2,545.879) (3,510.278) (4,2268.911) (5,41206.51) (6,31765.42) (7,nan) (8,nan) (9,nan) (10,nan)};
\end{axis}
\end{tikzpicture}
\vspace{-4mm}
\caption{Runtime on ten datasets (out-degree rumor set, $|S|{=}10$, $k{=}100$).}
\label{fig:outdeg_seed_time_bar}
\end{figure}
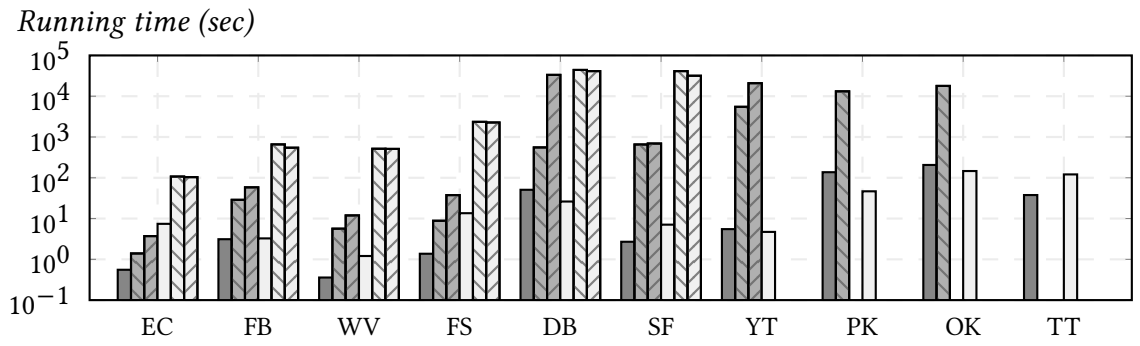
\begin{figure}[!t]
  \centering
  \begin{small}
  \pgfplotsset{
    area legend/.style={
      legend image code/.code={
        \draw[#1] (0cm,-0.1cm) rectangle (0.4cm,0.1cm);
      }
    },
    fsprobbar/.style={
      ybar,
      bar width=2.5pt,
      width=0.55\columnwidth,
      height=3.0cm,
      xmin=-0.5,
      xmax=9.0,
      enlarge x limits=0.05,
      enlarge y limits=false,
      clip=false,
      tick align=inside,
      tickwidth=1pt,
      major tick length=1.2pt,
      xtick={0.7,3.1,5.5,7.9},
      xticklabels={Original,WC,EXP,TRI},
      x tick label style={font=\tiny},
      y tick label style={font=\tiny},
      label style={font=\scriptsize},
      grid=major,
      grid style={dashed,gray!15},
      every axis plot/.append style={draw=black},
    },
  }
  
  \begin{tikzpicture}
  \begin{axis}[
    hide axis,
    scale only axis,
    width=\columnwidth,
    height=0.55cm,
    xmin=0, xmax=1,
    ymin=0, ymax=1,
    legend columns=6,
    legend style={
      draw=none,
      fill=none,
      font=\tiny,
      at={(0.5,0.5)},
      anchor=center,
      column sep=0.35em,
      row sep=0.12cm,
      nodes={inner sep=0.5pt},
    },
  ]
  \addlegendimage{area legend,fill=gray!95,draw=black}
  \addlegendentry{\ours}
  \addlegendimage{area legend,fill=gray!62,draw=black,postaction={pattern=north west lines,pattern color=black!55}}
  \addlegendentry{\cbfm}
  \addlegendimage{area legend,fill=gray!62,draw=black,postaction={pattern=north east lines,pattern color=black!55}}
  \addlegendentry{\sandimin}
  \addlegendimage{area legend,fill=gray!12,draw=black}
  \addlegendentry{\ourg}
  \addlegendimage{area legend,fill=gray!12,draw=black,postaction={pattern=north west lines,pattern color=black!50}}
  \addlegendentry{\gr}
  \addlegendimage{area legend,fill=gray!12,draw=black,postaction={pattern=north east lines,pattern color=black!50}}
  \addlegendentry{\ag}
  \end{axis}
  \end{tikzpicture}
  \par\vspace{-1mm}
  
  \subfloat[{\em Dec. spread}]{{
  \begin{tikzpicture}
  \begin{axis}[
    fsprobbar,
    ymode=log,
    log basis y=10,
    log origin=infty,
    ymin=10,
    ymax=1000,
    ylabel={\em Dec. spread},
    every axis y label/.style={at={(current axis.north west)},anchor=north west,xshift=3mm,above=0.5mm},
    ytick={10,100,1000},
    yticklabels={$10^{1}$,$10^{2}$,$10^{3}$},
    ytickmin=10,
    ytickmax=1000,
    minor y tick num=0,
    log ticks with fixed point,
    invoke before ticks/.code={%
      \pgfkeys{/pgfplots/ytick={10,100,1000}}%
    },
  ]
  \addplot[forget plot,fill=gray!95,draw=black,bar shift=-6.25pt]
    coordinates {(0.7,216.192) (3.1,539.194) (5.5,752.682) (7.9,33.392)};
  \addplot[forget plot,fill=gray!62,bar shift=-3.75pt,postaction={pattern=north west lines,pattern color=black!55}]
    coordinates {(0.7,210.606) (3.1,506.486) (5.5,724.984) (7.9,31.451)};
  \addplot[forget plot,fill=gray!62,bar shift=-1.25pt,postaction={pattern=north east lines,pattern color=black!55}]
    coordinates {(0.7,217.509) (3.1,539.783) (5.5,758.043) (7.9,33.604)};
  \addplot[forget plot,fill=gray!12,draw=black,bar shift=1.25pt]
    coordinates {(0.7,218.563) (3.1,545.435) (5.5,758.859) (7.9,33.693)};
  \addplot[forget plot,fill=gray!12,bar shift=3.75pt,postaction={pattern=north west lines,pattern color=black!50}]
    coordinates {(0.7,218.389) (3.1,547.744) (5.5,756.761) (7.9,33.968)};
  \addplot[forget plot,fill=gray!12,bar shift=6.25pt,postaction={pattern=north east lines,pattern color=black!50}]
    coordinates {(0.7,218.780) (3.1,549.355) (5.5,757.024) (7.9,34.151)};
  \end{axis}
  \end{tikzpicture}%
  }}%
  \subfloat[{\em Running time (sec)}]{{
  \begin{tikzpicture}
  \begin{axis}[
    fsprobbar,
    ymode=log,
    log basis y=10,
    log origin=infty,
  ymin=0.1,
  ymax=10000,
    ylabel={\em Running time (sec)},
    every axis y label/.style={at={(current axis.north west)},anchor=north west,xshift=5mm,above=0.5mm},
  ytick={0.1,1,10,100,1000,10000},
  yticklabels={$10^{-1}$,$10^{0}$,$10^{1}$,$10^{2}$,$10^{3}$,$10^{4}$},
  ytickmin=0.1,
  ytickmax=10000,
    minor y tick num=0,
    log ticks with fixed point,
    invoke before ticks/.code={%
      \pgfkeys{/pgfplots/ytick={0.1,1,10,100,1000,10000}}%
    },
  ]
  \addplot[forget plot,fill=gray!95,draw=black,bar shift=-6.25pt]
    coordinates {(0.7,1.233) (3.1,3.110) (5.5,3.964) (7.9,6.247)};
  \addplot[forget plot,fill=gray!62,bar shift=-3.75pt,postaction={pattern=north west lines,pattern color=black!55}]
    coordinates {(0.7,9.361) (3.1,57.341) (5.5,54.805) (7.9,23.269)};
  \addplot[forget plot,fill=gray!62,bar shift=-1.25pt,postaction={pattern=north east lines,pattern color=black!55}]
    coordinates {(0.7,38.871) (3.1,156.821) (5.5,93.069) (7.9,175.923)};
  \addplot[forget plot,fill=gray!12,draw=black,bar shift=1.25pt]
    coordinates {(0.7,5.189) (3.1,3.711) (5.5,3.764) (7.9,3.751)};
  \addplot[forget plot,fill=gray!12,bar shift=3.75pt,postaction={pattern=north west lines,pattern color=black!50}]
    coordinates {(0.7,1962.097) (3.1,3725.986) (5.5,3723.027) (7.9,1986.713)};
  \addplot[forget plot,fill=gray!12,bar shift=6.25pt,postaction={pattern=north east lines,pattern color=black!50}]
    coordinates {(0.7,2031.509) (3.1,3502.450) (5.5,3437.584) (7.9,1992.307)};
  \end{axis}
  \end{tikzpicture}%
  }}%
  
  \end{small}
  \vspace{-2mm}
  \caption{Performance on four IC edge-probability models on Flixster ($|S|{=}10$, $k{=}100$).}
  \label{fig:fs_prob}
  \end{figure}
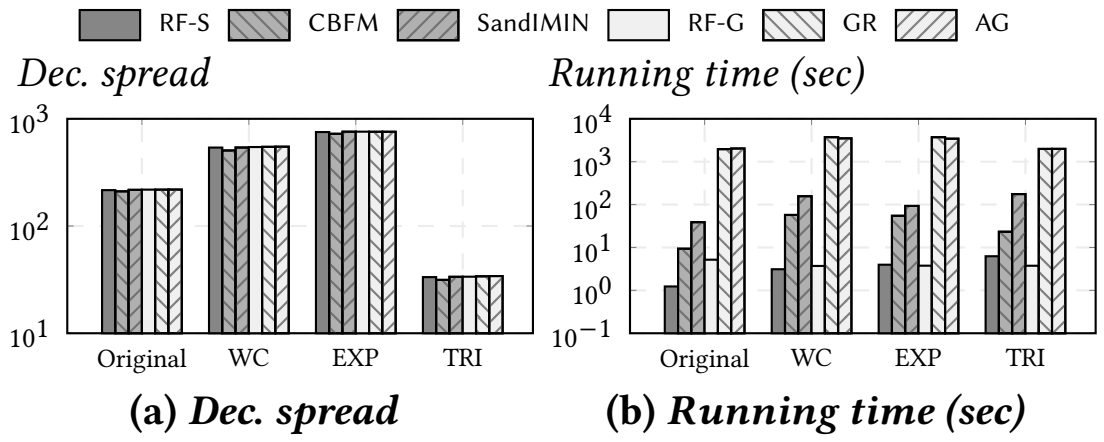
  

\spara{Exp-7: Vary edge probability distribution}
We evaluate robustness to the IC edge-probability model on Flixster (Fig.~\ref{fig:fs_prob}).
Besides the original weights, we test three variants: \emph{WC} ($p_{u,v}=\frac{1}{\abs{N_{\rm in}(v)}}$),
\emph{EXP} (independent exponential weights per in-neighborhood), and
\emph{TRI} (i.i.d.\ $p_e\in\{0.001,0.01,0.1\}$ per edge).
Within each model, all methods achieve nearly identical decision spread.
In terms of running time, \ours is the fastest among sandwich-based methods and \ourg is the fastest among greedy-based methods across all four models.
Thus, the efficiency and effectiveness of the proposed methods are stable under various edge probability distributions.

\end{document}